\documentclass[11pt]{article}
\usepackage[a4paper,margin=25mm]{geometry}
\usepackage{amsmath,amssymb,amsthm,booktabs,array,enumitem,hyperref,xcolor}

\hypersetup{colorlinks=true,linkcolor=blue,urlcolor=blue,citecolor=blue}
\usepackage{natbib}
\usepackage{cleveref}
\usepackage{pict2e}
\usepackage{tikz}
\newtheorem{theorem}{Theorem}[section]
\newtheorem{lemma}[theorem]{Lemma}
\newtheorem{proposition}[theorem]{Proposition}
\newtheorem{corollary}[theorem]{Corollary}

\newtheorem{example}{Example}
\newtheorem{remark}{Remark}
\newcommand{\PSC}{\mathrm{PSC}}

\newcommand{\rPJRp}{\text{rank-PJR+}}
\newcommand{\Top}{\operatorname{Top}}

\definecolor{proofideafill}{HTML}{FFF8DA}
\definecolor{proofideaicon}{HTML}{77581C}
\definecolor{reconfigalgorithmfill}{HTML}{C8E5E0}
\definecolor{reconfigalgorithmicon}{HTML}{285E55}
\definecolor{openquestionicon}{HTML}{5B407A}
\definecolor{tldrfill}{HTML}{EDF3FB}
\definecolor{tldrborder}{HTML}{A3B8D5}
\definecolor{tldricon}{HTML}{36577E}
\newcommand{\calloutlead}[3]{%
    \textcolor{#1icon}{\raisebox{-1.5pt}{\setlength{\unitlength}{1pt}#2}}%
    \enspace#3%
}
\newcommand{\proofcallout}[5][0pt]{%
    \noindent\par\nobreak\smallskip
    \begingroup
    \advance\leftskip by #1\relax
    \advance\rightskip by #1\relax
    \noindent\calloutlead{#2}{#3}{#4}#5\par
    \endgroup\smallskip
}
\newlength{\proofideainset}
\AddToHook{env/proof/begin}{\setlength{\proofideainset}{1em}}
\newcommand{\proofideabulbpath}{%
    \moveto(4.5,3.6)
    \curveto(4.43,4.4)(4.13,5.13)(3.6,5.8)
    \curveto(2.93,6.47)(2.6,7.17)(2.6,7.9)
    \curveto(2.6,9.63)(3.73,10.5)(6,10.5)
    \curveto(8.27,10.5)(9.4,9.63)(9.4,7.9)
    \curveto(9.4,7.17)(9.07,6.47)(8.4,5.8)
    \curveto(7.87,5.13)(7.57,4.4)(7.5,3.6)
    \closepath
}
\newcommand{\proofideabox}[1]{%
    \proofcallout[\proofideainset]{proofidea}{%
        \begin{picture}(12,13)
            \linethickness{0.55pt}%
            {\color{proofideafill}\proofideabulbpath\fillpath}%
            \proofideabulbpath\strokepath
            \put(4.8,2.35){\line(1,0){2.4}}
            \put(5.35,1.1){\line(1,0){1.3}}
            \put(6,11.7){\line(0,1){1.1}}
            \put(0.3,8.4){\line(1,0){1.2}}
            \put(10.5,8.4){\line(1,0){1.2}}
        \end{picture}%
    }{\emph{Proof idea}: }{#1}%
}
\newcommand{\reconfigalgorithmbox}[1]{%
    \proofcallout{reconfigalgorithm}{%
        \begin{picture}(25,13)
            {\color{reconfigalgorithmfill}%
                \multiput(2.5,3.6)(20,0){2}{\circle*{3.8}}
                \put(12.5,9.9){\circle*{3.8}}%
            }%
            \multiput(2.5,3.6)(20,0){2}{\circle{3.8}}
            \put(12.5,9.9){\circle{3.8}}
            \linethickness{0.5pt}%
            \Line(4.8,5.05)(10.2,8.45)
            \Line(14.8,8.45)(20.2,5.05)
            \linethickness{0.78pt}%
            \polyline(7.1,8.45)(10.2,8.45)(8.86,5.66)
            \polyline(18.86,7.84)(20.2,5.05)(17.1,5.05)
        \end{picture}%
    }{}{#1}%
}
\newcommand{\openquestionbox}[1]{%
    \proofcallout{openquestion}{%
        \begin{picture}(12,13)
            \put(6,6.5){\circle{10}}
            \put(6,6.5){\makebox(0,0){\scriptsize\bfseries ?}}
        \end{picture}%
    }{\emph{Open question}: }{#1}%
}
\newcommand{\tldrbox}[1]{%
    \noindent\par\nobreak\smallskip
    \noindent\begingroup
    \setlength{\fboxsep}{0.65em}%
    \setlength{\fboxrule}{0.35pt}%
    \fcolorbox{tldrborder}{tldrfill}{%
        \parbox{\dimexpr\linewidth-2\fboxsep-2\fboxrule\relax}{%
            \calloutlead{tldr}{%
                \begin{picture}(15,13)
                    \linethickness{0.55pt}%
                    \qbezier(1,10.2)(4.7,11)(7.5,9)
                    \qbezier(7.5,9)(10.3,11)(14,10.2)
                    \qbezier(1,4.2)(4.7,5)(7.5,3)
                    \qbezier(7.5,3)(10.3,5)(14,4.2)
                    \put(1,4.2){\line(0,1){6}}
                    \put(7.5,3){\line(0,1){6}}
                    \put(14,4.2){\line(0,1){6}}
                    \qbezier(2.8,7.8)(4.2,8.1)(5.9,7.5)
                    \qbezier(9.1,7.5)(10.8,8.1)(12.2,7.8)
                    \qbezier(2.8,6.15)(4.2,6.45)(5.9,5.85)
                    \qbezier(9.1,5.85)(10.8,6.45)(12.2,6.15)
                \end{picture}%
            }{\textbf{TL;DR}\par}#1%
        }%
    }%
    \endgroup\par\smallskip
}

\title{All's Fair that Ends Fair? Reconfiguring Proportional Committees with Ordinal Preferences}
\author{
  Chris Dong\\
  {\small Hasso Plattner Institute, University of Potsdam}
  \and
  Jannik Peters\\
  {\small Shanghai University of Finance and Economics}
}
\date{5 October 2026}
\begin{document}
\maketitle
\begin{abstract}
    We study the proportional multiwinner voting problem with ordinal preferences from the perspective of combinatorial reconfiguration. Given two committees, we say that these are connected within a proportionality notion if, starting from one committee, we can swap out single candidates until we arrive at the other while maintaining proportionality at each step.
    We show that committees satisfying proportionality for solid coalitions (PSC) is always connected. For this purpose, we prove that candidates within PSC committees can be enumerated to satisfy what we call the ordered exchange property.
    We further consider strong PSC and prove connectedness in a similar fashion. 
    For the rank-based proportionality notions of \citet{BrPe23a} (rank-JR and rank-PJR+), we show that their respective sets can be disconnected, just like strong PSC intersected with rank-PJR+. However, one can always connect two rank-JR (rank-PJR+) committees via a sequence of approximate $3$-rank-JR ($3$-rank-PJR+) committees while on the other hand, we give a lower bound of $(2-\varepsilon)$ for every $\varepsilon > 0$. Further, while the committees of the expanding approvals rule may be disconnected in rank-JR, one can always connect two of these via a sequence of $1.5$-rank-PJR+ committees. Further, we show that for any of the rank-based axioms, determining whether or not two committees are connected is PSPACE-complete. 
    Finally, we consider the notion of local-stability and obtain similar results compared to the rank-based notions: while we cannot always connect two locally stable committees while maintaining local stability, we can guarantee connection by allowing the interim committees to satisfy a parameterized version of local stability.
    %Finally, we also extend this framework to the notion of local-stability and show that one can always connect two approximate locally stable committees via a set of (slightly worse) approximate locally stable committees.
\end{abstract}
\section{Introduction}
\sloppy
In the multiwinner voting problem with ordinal preferences, the goal is to aggregate strict preference rankings of voters over candidates into a fixed-size outcome. Formally, the aggregation is modeled via so-called voting rules, which take as input a fixed set of rankings and output a fixed size committee (i.e., subset of the candidates).
%A large part of the research in ordinal multiwinner voting focuses on the design and analysis of \emph{proportional} multiwinner voting rules, which proportionally reflect the electorates preferences in the chosen committee.
%That is rules that take a fixed set of rankings as input and output a fixed size committee (i.e., subset of the candidates) that is supposed to proportionally represent the input rankings. 
%Particularly, the proportionality of such committees is usually evaluated via so-called proportionality axioms, binary properties that for each given committee decide whether or not it is proportional. 
An important desideratum in multiwinner voting is to proportionally reflect the electorate's preferences in the chosen committee.
Therefore, a large part of the research studies the design and analysis of proportionality notions, which distinguish proportional from unproportional committees, and voting rules which only choose committees satisfying these notions.
However, much of the work focuses on a oneshot setting, i.e., the election of a single committee. This often does not accurately reflect the complications that may arise in the real world.
Indeed, \citet{BoNi21a} see it as an important next step (for the general computational social choice community) to investigate more complicated structures, including the relationship between different solutions in the same instance. 
This paper investigates such a setting: consider the situation that a new committee is elected. To instantiate it, the previously active committee must retire. However, if we retire the old committee at once, the new committee members do not benefit at all from the experience of the old committee. Therefore, a better approach is to replace small groups of committee members step by step, so that the transition process takes place smoothly. %Since one-shot elections are well-understood, 
It is easy to choose both the old and the new committee such that they are proportional. However, can we perform the replacement process such that all \emph{interim} committees are proportional, too?

In this paper, we address this question through the lens of combinatorial reconfiguration \citep{Nish18a, vdHe13a}. 
In more detail, we assume that we are given two committees, both satisfying a given proportionality axiom, and we ask whether or not we can reach one committee from another via a sequence of neighboring committees that all satisfy the proportionality axiom. Neighboring in this context means that the committees differ only by a swap of two candidates.\footnote{All algorithms in our paper still work if we replace the assumption of one fixed swap with a constant number of fixed swaps each round, and most negative results remain to hold.} 
Translating our question to the reconfiguration setting, we ask whether or not the space of proportional committees is \emph{connected}. Therefore, the reconfiguration framework simultaneously reveals structural properties of the studied proportionality notions and is therefore interesting for understanding the proportionality notions themselves.
For example, the previous works of \citet{DFPS25a} and \citet{CHS24a} analyzed the multiwinner reconfiguration problem under approval-based, i.e., dichotomous, voter preferences. 
They showed that neither the set of optimal committees under ``proportional'' scoring rules (such as the proportional approval voting or Chamberlin-Courant rule) \citep{CHS24a}, nor the set of committees satisfying axioms such as justified representation \citep{DFPS25a} are connected. However (in the case of the latter negative result) one benefit might be that disconnectedness could be used to identify particularly bad committees among the ones satisfying the given proportionality notion. In particular, \citeauthor{DFPS25a} were able to show that all commonly used voting rules choose committees that all lie in the connected component of the ``JR graph''.
\subsection{Our Contribution}
We extend the analysis of reconfiguration problems to the \emph{ordinal} multiwinner voting setting, in which voters submit linear orders over the candidates. In particular, we study the connectivity of the proportionality axiom of \emph{proportionality for solid coalitions (PSC)} \citep{Dumm84a} and of the rank-based axioms of \citet{BrPe23a}. For PSC, we show that 
%(contrary to all proportionality axioms in approval-based multiwinner voting) 
the set of PSC committees is connected. That is any PSC committee can reach any other PSC committee via a path of committees that all also satisfy PSC. This is remarkable, as in the approval-based setting, no studied proportionality notion or proportional scoring objective exhibited this property. In more detail, we prove connectivity by showing that PSC satisfies a property which we call \emph{ordered exchange}. %, which may be of independent interest. 
While this connectivity comes with a polynomial time algorithm and path lengths bounded by the committee size, finding shortest paths is NP-complete. Further, we investigate the rank-based axioms of \citet{BrPe23a}. Under these, the set of outcomes can be highly disconnected and checking whether two committees are connected is PSPACE-complete. We further answer an open question of \citet*{AGL26a} and show that the set of committees satisfying both their Strong-PSC notion and rank-PJR+ together are not connected, while our proof for connectedness of PSC also extends to show connectedness of Strong-PSC.  We can, however, still connect two different proportional committees if we relax the proportionality requirements on the interim committees by a multiplicative factor.
%via a sequence of committees that all satisfy a multiplicative weakening of the axiom.

\subsection{Related Work} 
% \citet{AEF+17a} propose the notion of local stability, requiring that no subset of voters can deviate to a candidate they all find better than the currently best candidate they obtain from the committee. \citet{AzLe20a} propose the expanding approvals rule
Besides the aforementioned works on reconfiguration, there are several works on ordinal multiwinner voting settings in which the candidate set, chosen committees , or instance in general are in some sense dynamic. \citet{BFK22fix} studied a model where voter preferences change after each time step. Their goal is to maintain voter satisfaction with a bounded amount of candidate swaps in each step for which they studied the (parameterized) complexity. \citet{DoPe25a} study how to restore proportionality after the addition or removal of a candidate to the feasible set. In particular, they showed that PSC can be maintained while only adding candidates, while the same is impossible for rank-JR or for PSC when candidates can also be removed. Recently, \citet{HST26a} studied a temporal setting in which a candidate is elected at each time-step and voter preferences may change over time.

In the related setting of approval-based multiwinner voting, \citet{DHLS22a} studied an online setting where candidates appear over time and after each candidate appeared it either needs to be irrevocably included or excluded from the committee. The same setting was also studied by \citet{PiPa26a} with more general (not just approval) preferences In a different online \citet{BDI+23a} the candidates are known in advance but have to be queried about their availability and are potentially unavailable. This setting is also closely related to the setting of \citet{OhPe26a} who studied whether one can select a committee that is robust to committee members resigning. 

Finally, reconfiguration of fairness notions has also been studied in settings distinct from ordinal multiwinner voting. Besides the two aforementioned works of \citet{CHS24a} and \citet{DFPS25a}, \citet{BFG26a} study the reconfiguration of (fractionally) Pareto-optimal committees in approval-based multiwinner voting. 
In fair allocation, \citet{IKSY24a} investigated how to restore fairness of an allocation through a sequence of exchanges.  Further, \citet{FrSu26a} considered the task of reconfiguring between two allocations satisfying envy freeness up to $k$ items while maintaining fairness along the reconfiguration path, whereas \citet{IIK+25a} did the same for envy-free matchings. Finally, in their classic work \citet{ito2011complexity} introduced reconfiguration for several settings including matching and proved that many reconfiguration tasks obtained from NP-hard problems are PSPACE-complete.

\section{Preliminaries}
For a natural number $j \in \mathbb{N}$, we write $[j] = \{1,\dots,j\}$.
Let $N= [n]$ be the set of $n$ voters and let $C$ be the set of $m$ candidates. We are also given a \emph{target size} $k\in[m]$, and given this target size, a \emph{committee} $W\subseteq C$ is a set of $k$ candidates.
Each voter $i$ submits their \emph{preference relation}, a linear order over $C$ denoted by $\succ_i$. The collection of preference relations is called a \emph{(preference) profile} $P= (\succ_i)_{i\in N}$. Given 
a profile $P$ and a target size $k$, we call $(P,k)$ an \emph{instance}. Given an instance $(P,k)$, a \emph{multiwinner voting rule} $f$ outputs a non-empty set of committees $f(P,k)\subseteq \binom{C}{k}$. 

\paragraph{Proportionality axioms.} A \emph{proportionality axiom} $X$ also outputs a set of committees for each instance, but this set can be empty. Let the target size $k$ be given. We say that $S\subseteq N$ is $\ell$-large, if $\lvert {S} \rvert \ge \ell \frac nk$. We say that $S$ is \emph{solid} over $T\subseteq C$, if $a\succ_i b$ for all $a\in T$, $b\in C\setminus T$, and $i\in S$. We further say that $S$ is $\ell$-cohesive at rank $r\in [m]$, if $S$ is $\ell$-large and $\lvert \bigcap_{i\in S} A_i^r \rvert \ge \ell$. Here, $A_i^r\subseteq C$ denotes the set of candidates voter $i$ ranks in the top $r$ positions. Complementary, we denote by $N_r(c)\subseteq N$ the set of voters who rank $c$ at rank $r$ or higher.

Let an instance $(P,k)$ be given. A set of candidates $C'\subseteq C$ satisfies \emph{proportionality for solid coalitions} (PSC), if for any group $S$ that is $\ell$-large and solid over some $T\subseteq C$, it holds that $\lvert C'\cap T \rvert \ge \min(\ell, \lvert T\rvert)$. Further, \citet{AGL26a} and \citet{MiKi26a} recently introduced the notion of Strong-PSC (with \citeauthor{MiKi26a} calling it Robust PSC). A set $C'\subseteq C$ satisfies \emph{strong proportionality for solid
coalitions} (Strong-PSC) \citep[Definition~4]{AGL26a} if, for all disjoint
sets $T,D\subseteq C$, $\ell \in [k]$, every group $S\subseteq N$ that is solid over $T$
in the profile restricted to $C\setminus D$ and $(\ell+\lvert D\rvert)$-large it holds that $\lvert C'\cap T\rvert \ge \min\{\ell,\lvert T\rvert\}.$

A set $C'\subseteq C$ satisfies \emph{rank-justified representation (rank-JR)} \citep{BrPe23a}, if for every group $S$ and any $r \in [m]$ such that $S$ is $1$-cohesive at rank $r$, we have that $\lvert \bigcup_{i\in S} A_i^r \cap C'\rvert \ge 1$ and $C'\subseteq C$ satisfies \emph{rank-proportional justified representation plus (rank-PJR+)} \citet{BrPe23a}, if for any group $S$, any $\ell$ such that $S$ is $\ell$-large, and for which there exists an $c\in  \bigcap_{i\in S} A_i^r \setminus C'$, we have that $\lvert \bigcup_{i\in S} A_i^r \cap C'\rvert \ge \ell$.

When $X,Y$ are proportionality notions such that $X(P,k) \subseteq Y(P,k)$ for all instances $(P,k)$, we say that $X$ is a \emph{refinement} of $Y$ and write $X\subseteq Y$ If $f$ is a voting rule and $f(P,k) \subseteq Y(P,k)$, we say that $f$ \emph{satisfies} $Y$.

\paragraph{Reconfiguration.} Given a target size $k$, the \emph{adjacency graph} $G=(\binom{C}{k}, E)$ consists of one node for each committee, with $\{W,W'\}\in E$ whenever the committees are \emph{adjacent}, i.e., $\lvert W\setminus W'\rvert = \lvert W'\setminus W \rvert = 1$.
Given a set of committees $\mathcal W$, we say that $W,W'$ are \emph{connected} in $\mathcal W$ if
there is a path in the adjacency graph restricted to $\mathcal W$ as node set, i.e., if there exists $t\in \mathbb N$ and $W^1\dots W^t\in\mathcal W$ such that $W= W^1$ is adjacent to $W^2$ is \dots is adjacent to $W^{t-1}$ is adjacent to $W^t= W'$.

We say that a proportionality axiom or rule $X$ (think, e.g., STV, EAR, PSC or rank-PJR+) is connected in proportionality axiom $Y$, if $X\subseteq Y$ and for all instances $(P,k)$ and all $W,W'\in X(P,k)$, it holds that $W,W'$ are connected in $Y(P,K)$.

\section{Proportionality for Solid Coalitions}
We begin with the notion of PSC. Perhaps surprisingly, we can show that the set of PSC committees is indeed connected. 
Building upon the characterization of PSC of \citet{AzLe22a}, we show that the set of PSC committees exhibits a property that we call ordered exchange (which may be of independent interest). Roughly speaking, \citeauthor{AzLe22a} prove that a committee satisfies PSC if and only if it can be chosen starting from the empty set by greedily addressing PSC violations. Using these greedy choices, each PSC committee $W$ implicitly carries with it an ordering of its contained candidates $c_1,\dots,c_k$. We prove that given any commitee $W'\neq W$ also satisfying PSC, we can, with a single candidate swap, increase the prefix length (of $c_1,\dots,c_k$) of $W$ that is contained in $W'$ while maintaining PSC.
The connectedness of PSC stands in contrast to the results in approval-based committee voting (in which even the set of JR committees is disconnected) \citep{DFPS25a} and to the corresponding results in fair division, in which, for instance, the set of EF1 allocations might be disconnected \citep{FrSu26a}. We begin by showing the ordered exchange property.

\begin{theorem}\label{thm:PSC_Weak_Exchange}
    Let $W\in PSC(P,k)$ be a committee satisfying PSC. Then, there exists an ordering of the candidates $c_1,\dots,c_k \in W$ such that the following holds: for each $W'\in \PSC(P,k) \setminus \{W\}$, let $j\in [k]$ be the first index such that $c_j\notin W'$. Then, there exists $c\in W' \setminus \{c_1,\dots,c_j\}$ such that $(W' \cup \{c_j\})\setminus \{c\}$ satisfies PSC.
\end{theorem}
We say that PSC satisfies the \emph{ordered exchange property}. This property is notably stronger than requiring connectivity of PSC. Hence, as an immediate corollary we get following corollary.
\begin{corollary}\label{cor:psc-connectivity}
    The set of PSC committees is connected. Two PSC committees can always be reconfigured with at most $k$ swaps. 
\end{corollary}

To prove this result, we introduce the \emph{minimal-demand rule} terminology of \citeauthor{AzLe22a}. Formally, given a set of candidates $W \subseteq C$ and rank $r \in [m]$ we say that a group of voters $N' \subseteq N$ of size $\lvert N'\rvert \ge \ell \frac{n}{k}$ has an $r$-demand over a set of candidates $C' \subseteq C$ if $\lvert C'\rvert = r$, $N'$ form a solid coalition over $C'$, and $\lvert C'\cap W\rvert < \min(\ell, r)$. A minimal demand rule works as follow: we intialize our committee $W = \emptyset$ and our rank $r = 1$. While there exists a group of voters $N' \subseteq N$ with an $r$-demand over a group of candidates $C' \subseteq C$ we add a candidate from $C'\setminus W$ to $W$. As shown by \citeauthor{AzLe22a}, a committee satisfies PSC if and only if it is the output of some execution of a minimal demand rule. 
%\proofideabox{To prove the ordered exchange property, we consider a run $c_1\to \dots \to c_k$ of the minimal demand rule that outputs $W= \{c_1,\dots,c_k\}$, and alter this run: we first let the run select the sequence $c_1 \to \dots \to c_j$ up to the first $c_j$ not contained in $W'$. Then, we complete this run using only candidates from $W'$. Effectively, we have then swapped in $c_j$ while removing only one candidate from $W'$.} %This is always possible, as $X$ satisfies PSC and therefore must meet all demands. 
\begin{proof}[Proof of Theorem \ref{thm:PSC_Weak_Exchange}]
    Let $W\in \PSC(P,k)$ . Since it is the output of a minimal demand rule, let $c_1, \dots, c_k$ be ordered by their addition via the minimal demand rule to $W$. Let now any $X\in \PSC(P,k)\setminus \{W\}$ be given. Let $i$ be the index such that $c_j\in X$ for all $j<i$ but $c_i\notin X$. It suffices to prove that there exists a run of the greedy demand rule $d_1,\dots,d_k$ such that $d_j = c_j $ for all $j\le i$, and such that $d_j \in X$ for all $j>i$.
    Clearly, $c_1,\dots,c_i$ is a valid start for the greedy demand rule, as $W$ can be constructed this way. Now, we claim that all further demands can be met by candidates in $X$. Let $j$ be the current working index, i.e., let $d_1,\dots d_{j-1}$ be already added by the minimal demand rule. We consider now any minimal demand at some rank $r\in [m]$ with some $\ell\in [k]$ such that some $S\subseteq N$ is $\ell$-large and has $A_i^r = T$ for all $i\in S$, but $\lvert T \cap \{d_1,\dots,d_{j-1}\} \rvert < \min(\lvert T \rvert, \ell)$. Since $X$ satisfies PSC, $S$ cannot witness a PSC violation of $X$, i.e., $\lvert T\cap X \rvert \ge \min(\lvert T \rvert, \ell)$. Therefore, $(T\cap X) \setminus \{d_1,\dots,d_{j-1}\} \neq \emptyset$ and we can choose $d_j\in X$. This proves the claim.
\end{proof}

This proof of the ordered exchange property leads to a simple reconfiguration algorithm, which we briefly sketch:
\reconfigalgorithmbox{Given two PSC committees $W$, $W'$, determine the order in which the greedy demand rule would add the candidates to obtain $W'= \{c_1,\dots, c_k\}$. Determine the prefix contained in $W$, i.e., $j\in \{1,\dots,k\}$ s.t. $c_1,\dots, c_{j-1} \in W$ and $c_{j}\notin W$. Swap $c_j$ into $W$, and use a greedy demand run starting from $\{c_1,\dots,c_j\}$ to determine which candidate $d$ from $W$ we can remove without violating PSC. Set $W^j = (W \setminus \{d\})\cup \{c_j\}$, and continue the process with $W^j$ and $W'$ by swapping in $c_{j+1}$.
}

Recall that we swap one candidate in each step. Therefore, when the two given committees $W,W'$ are disjoint, the path obtained from the ordered exchange property of length $k$ is optimal. However, when $W, W'$ are not disjoint, the shortest possible paths between $W$ and $W'$ require only $k-\lvert W\cap W'\rvert$ swaps. Can we take such shortest paths without sacrificing PSC? We henceforth say that a path between $W$ and $W'$ is \emph{perfect}, if it is of length $k-\lvert W\cap W'\rvert$ and all committees on it satisfy PSC. %Do perfect paths guaranteeing PSC always exist? 
The following example shows that perfect paths need not exist.

\begin{example}\label{ex:no-perfect-psc-path}
\definecolor{pscprofilea}{HTML}{EEDD88}
\definecolor{pscprofileb}{HTML}{EE8866}
\definecolor{pscprofilec}{HTML}{77AADD}
\definecolor{pscprofiled}{HTML}{FFAABB}
\definecolor{pscprofileshared}{HTML}{F2F2F2}
\tikzset{psc profile badge/.style={circle,minimum size=4.65mm,inner sep=0pt,
    font=\small,draw=black!26,line width=0.25pt}}
\newcommand{\psccandidate}[2]{%
    \mathord{\tikz[baseline=(candidate.base)]{%
        \node[psc profile badge,minimum size=4.1mm,fill=pscprofile#1!87]
            (candidate) {$#1_{#2}$};
    }}%
}

Consider the following instance with $n=8$ and $k=4$, where each row corresponds to the ballot of one voter.
\begin{center}
\newcommand{\pscprofilerow}[2]{%
    \foreach \family/\subscript [count=\rank] in {#2}{%
        \pgfmathsetmacro{\rankx}{0.94+0.93*(\rank-1)}%
        \node[psc profile badge,fill=pscprofile\family!87] at (\rankx,#1) {$\family_{\subscript}$};
        \ifnum\rank<10\relax
            \node[rank separator] at (\rankx+0.465,#1) {$\succ$};
        \fi
    }%
}
\begin{tikzpicture}[
    rank separator/.style={font=\scriptsize,inner sep=0pt,text=black!47},
    heading/.style={font=\normalfont\footnotesize,inner sep=0pt,text=black!67},
    shared ranks/.style={draw=black!27,fill=pscprofileshared,
        rounded corners=0.9mm,line width=0.35pt}
]
    \node[heading] at (5.125,1.08) {Rank};
    \foreach \rank in {1,...,10}{%
        \node[heading] at ({0.94+0.93*(\rank-1)},0.64) {\rank};
    }

    \draw[shared ranks] (0.60,0.33) rectangle (3.15,-0.87);
    \pscprofilerow{0}{d/1,a/1,b/1,c/1,c/2,a/2,b/2,d/2,d/3,d/4}
    \pscprofilerow{-0.54}{a/1,b/1,d/1,c/1,c/2,a/2,b/2,d/2,d/3,d/4}

    \draw[shared ranks] (0.60,-0.99) rectangle (3.15,-2.19);
    \pscprofilerow{-1.32}{d/2,a/1,b/2,c/1,c/2,a/2,b/1,d/1,d/3,d/4}
    \pscprofilerow{-1.86}{b/2,a/1,d/2,c/1,c/2,a/2,b/1,d/1,d/3,d/4}

    \draw[shared ranks] (0.60,-2.31) rectangle (3.15,-3.51);
    \pscprofilerow{-2.64}{d/3,a/2,b/1,c/1,c/2,a/1,b/2,d/1,d/2,d/4}
    \pscprofilerow{-3.18}{b/1,a/2,d/3,c/1,c/2,a/1,b/2,d/1,d/2,d/4}

    \draw[shared ranks] (0.60,-3.63) rectangle (3.15,-4.83);
    \pscprofilerow{-3.96}{d/4,a/2,b/2,c/1,c/2,a/1,b/1,d/1,d/2,d/3}
    \pscprofilerow{-4.50}{a/2,b/2,d/4,c/1,c/2,a/1,b/1,d/1,d/2,d/3}
\end{tikzpicture}
\end{center}
    Consider the two committees $W_1 = \{\psccandidate{a}{1}, \psccandidate{a}{2}, \psccandidate{c}{1}, \psccandidate{c}{2}\}$
    and $W_2 = \{\psccandidate{b}{1}, \psccandidate{b}{2}, \psccandidate{c}{1}, \psccandidate{c}{2}\}$.
    We note that these two committees have distance $2$ and both satisfy PSC. All committees on shortest paths between $W_1$ and $W_2$ are of the form
    $\{\psccandidate{a}{i}, \psccandidate{b}{j}, \psccandidate{c}{1}, \psccandidate{c}{2}\}$.
    Now, independent of which $\psccandidate{a}{s}\neq \psccandidate{a}{i}$ and $\psccandidate{b}{t}\neq \psccandidate{b}{j}$ candidate are missing from such a committee, there are two voters who form a solid coalition at $r=3$ over \fcolorbox{black!27}{pscprofileshared}{$\psccandidate{a}{s},\psccandidate{b}{t}, \psccandidate{d}{\ell}$} while receiving neither of them. Hence, the intermediate committee does not satisfy PSC.
\end{example}

Even without guaranteed existence of perfect reconfiguration paths, it would be desirable if we could provide a perfect reconfiguration path whenever one exists. However, our next result entails that this is intractable, as deciding whether a perfect path between two PSC committees exists is NP-complete.

Before we show this, we need a short lemma to help in our construction. 
\begin{lemma}
Let $C'$ be a set of candidates and  $T_1, \dots, T_k \subseteq C'$ be subsets of candidates of size $1 \le \lvert T_i\rvert\le k$. Then there exists a (polynomial-time constructable) instance $(P,k)$ with $C'\subseteq C$ in which a committee $W \subseteq C'$ satisfies PSC if and only if $W \cap T_i \neq \emptyset$ for every $i \in [k]$.
\label{lem:hitting}
\end{lemma}
\begin{proof}
    As our candidates, we additionally add a set of dummy candidates $D = \{d_1^1, d_1^2, \dots, d_k^1, d_k^2\}$ and set $C = C' \cup D$. For each $i \in [k]$ we add two voters with preferences
    \begin{itemize}
        \item $d_i^1 \succ T_i \succ d_i^2 \succ C' \setminus T_i \succ D \setminus \{d_i^1, d_i^2\}$;
        \item $d_i^2 \succ T_i \succ d_i^1 \succ C' \setminus T_i \succ D \setminus \{d_i^1, d_i^2\}$;
    \end{itemize}
    with the order in each set being arbitrary. 

    Thus, we have $n = 2k$ and therefore $\frac{n}{k} = 2$. 

    Now let $W \subseteq C'$. If there exist a set $T_i$ with $T_i \cap W = \emptyset$, then the two corresponding voters would form a solid coalition over $T_i \cup \{d_i^1, d_i^2\}$ from which they receive no candidate. Thus, $W$ would not satisfy PSC in this case. 

    On the other hand, we notice that the only non-trivial solid coalitions are either from voters belonging to the same set $T_i$ or include the entire set $C'$ in their solid coalition (as no voters belonging to different sets rank the same dummy candidates in their top choices). Since $W$ contains the entirety of $C'$ this means that the only PSC violation can be via two voters belonging to the same set. Hence, if $W$ violates PSC there must exist a set $T_i$ with $T_i \cap W = \emptyset$.
\end{proof}
Using this lemma we can now show that, given an instance and two committees, it is hard to decide if there is a perfect path connecting them consisting only of PSC committees.
\begin{theorem}\label{thm:perfect-psc-path}
    Deciding whether there exists a perfect path between two PSC committees is NP-complete.
\end{theorem}
\begin{proof}
    We reduce from the NP-hard betweenness problem. In it, we are given a set $X = \{x_1, \dots, x_p\}$ of elements and $t$ triples $\mathcal{T} = \{(x^1_1, x^1_2,x^1_3), \dots, (x^t_1, x^t_2, x^t_3))\}$. The question is, whether there exists a linear order $R$ over $X$ such that either $x^i_1 \mathrel R x^i_2 \mathrel R x^i_3$ or  $x^i_3 \mathrel R x^i_2 \mathrel R x^i_1$ for every $i \in [t]$ (that is the middle element of the triple is always between the other two elements). 

    For our multiwinner voting instance, we first create two candidates $a_x$ and $b_x$ for each element $x \in X$. We add $2t$ padding candidates $P$, and set $C' = \{a_x, b_x \mid x \in X\}\cup P$. We will consider the following subsets of $C'$: $\{\{a_x, b_x\} \mid x\in X\}$ and $\{\{a_x, a_z, b_y\}, \{b_x, b_z, a_y\} \mid (x,y,z) \in \mathcal{T}\}$. These are $p + 2t$ sets and hence by \Cref{lem:hitting} there exists an instance with $k = p+2t$ in which a committee $W\subseteq C'$ satisfies PSC if and only if $W$ has a non-empty intersection with every set. 
    %We additionally pad the instance which $2t$ padding candidates $P$ that are at the end of every preference list. These candidates do not change anything about whether or not a committee satisfies PSC.  

    We take as our first committee $\{a_x \mid x \in X\} \cup P$ and as our second committee $\{b_x \mid x \in X\} \cup P$. We note that his reduction runs in polynomial-time. Both committees intersect every set and thus satisfy PSC by \Cref{lem:hitting}. Further, a shortest path between the committees can only exchange $a$ for $b$ candidates. 

    First, assume that there exists a linear order $R$ satisfying the betweeness condition and assume that the candidates are ordered $x_1, \dots, x_p$ following the linear order. We create a path from our first committee to the second by swapping $a_{x_i}$ with $b_{x_i}$ in step $i$. Hence, any intermediate committee has the form $P \cup \{b_{x_1}, \dots b_{x_i}\}\cup \{ a_{x_{i+1}},\dots, a_{x_p}\}$. First, any set in $\{a_x, b_x \mid x \in X\}$ obivously has a non-empty intersection with this committee. Second, for any set in $\{\{a_x, a_z, b_y\}, \{b_x, b_z, a_y\} \mid (x,y,z) \in \mathcal{T}\}$ either $x\mathrel R y \mathrel R z$ or $z \mathrel R y \mathrel R x$ has to hold. Without loss of generality we assume that this is $x \mathrel R y \mathrel R z$ and hence, if $b_y \notin W$ we must have $a_z \in W$ (and therefore a non-empty intersection with the first part) and if $a_y \notin W$ and analogously if $a_y \notin W$ we must have $b_x \in W$. Hence, all sets have a non-empty intersection and every committee on the path satisfies PSC.

    Second, assume that we have a shortest path consisting only of PSC committees. As observed before every swap must consist of an $a$ and a $b$ candidate. We further observe that, indeed, every such swap must by $a_x$ for $b_x$ for some element $x \in X$ as otherwise one $\{a_x, b_x\}$ set would have an empty intersection. Let $x_1, \dots, x_p$ be the order of the elements in which they get swapped. Assume that some triplet $(x,y,z)$ of this order does not satisfy betweeness. Then, $y$ is swapped either before $x$ and $z$ or after $x$ and $z$.
    %Thus, there exists a triple $(x_i, x_j, x_h) \in \mathcal{T}$ such that without loss of generality $j < i < h$. But then, after $i$ swaps, the committee contains $b_{x_j}, a_{x_i}, a_{x_h}$ and has an empty intersection with the second of the corresponding sets. 
    But then, if we swap $y$ before $x$ and $z$, after swapping $y$, the committee does not contain any of $\{b_x,b_z,a_y\}$. Similarly, if we swap $y$ after $x$ and $z$, before swaping $y$, the committee does not contain any of $\{a_x,a_z,b_y\}$.
    Hence, the committee would not satisfy PSC and thus the ranking must satisfy the betweeness condition.

    The completeness of the problem follows from the fact that one can verify whether a given committee satisfies PSC in polynomial-time \citep{BrPe23a}. Hence, we can simply guess the perfect path consisting of PSC committees and verify that every single one satisfies PSC in polynomial-time. \qedhere
\end{proof}

\subsection{Strong-PSC}\label{sec:strong-psc}
Finally, we turn to the recently introduced notion of Strong-PSC introduced independently by \citet{AGL26a} and \citet{MiKi26a} (who called it Robust PSC). Here, we show that Strong-PSC is also connected. In fact, we show this via the exact same route, that is we also provide a characterization of Strong-PSC via minimum demand-like rules from which the connectedness then follows in the same fashion. 

For this, for a given set $W \subseteq C$ of candidates and cutoff $r \in [m]$\footnote{It would be wrong to call it a rank, as will be evident shortly.} we say that a group $N' \subseteq N$ of size $\lvert N'\rvert \ge (\ell + d)  \frac{n}{k}$ has a \emph{strong $\ell$-demand (at cutoff $r$)} over a set of candidates $C' \subseteq C$ of size $r$ for some $\ell\in [k]$ if there exists $D \subseteq C \setminus C'$ of size $\lvert D\rvert = d$ such that $N'$ is solid over $C'$ in the instance restricted to $C \setminus D$. Then, $N'$ is entitled to be represented by $\min(\ell, r)$ from $C'$. 
%In other words, $C'$ is a set of candidates witnessing a Strong-PSC violation together with $N'$. 

A \emph{minimal strong demand rule} now works exactly as in the PSC case. We start with an empty committee $W = \emptyset$ and rank $r = 1$. While, for any $\ell\in [k]$, there exists a group $N' \subseteq N$ with a strong $\ell$-demand at cutoff $r$ over a group of candidates $C' \subseteq C$ with $\lvert C'\cap W\rvert < \min(\ell, r)$, we add a candidate from $C'\setminus W$ to $W$. When none exists, we increase $r$ by one. This process terminates once $r = m$ and no strong demand satisfies above inequality.
We now show that the characterization of \citet{AzLe21a} for PSC also extends to Strong-PSC.
\begin{theorem}\label{thm:strong-psc-demand}
    A committee $W$ satisfies Strong-PSC if and only if it is the output of a minimal strong demand rule.
\end{theorem}
\begin{proof}
    All outputs of minimal strong demand rules satisfy strong-PSC by design, as these terminate only after no group has a claim to a violation. 
    
    It remains to prove that all outputs are of size $k$.
    For this purpose, note that each outcome requires size at least $k$ due to strong demands of $N$ at $r= m$. To prove that the outcome size does not exceed $k$, we grant each voter a budget of $\frac kn$ and each candidate a cost of $1$ and prove that the voters are able to afford all candidates in $W$ in the following fashion.
    
    \begin{itemize}
        \item Enumerate the candidates in $W$ via $c_1,\dots , c_t$ such that these are elected by the minimal demand rule in this order. By definition of the rule, for each $j\le t$, some voter set $S_j$ had an unmet strong demand, deleting some candidates $D_j$ and being solid in the resulting instance over some candidates $T_j$. Recall that $S_j$ needs to be large enough to afford both the deletion of $D_j$ of $y$ candidates and being able to purchase $x$ candidates from $T_j$ while for the current working committee $W^j$ we have $\lvert W^j\cap T_j\rvert \le x-1$.
        \item The voters proceed in order. Each voter $i$ starts at $r=1$ and increases $r$ until for at least one $T_j$, we have $T_j\subseteq A^r_i$. We let the voter spend as much of their budget as possible on all such $c_j$ which are not fully purchased yet, then increase $r$ and repeat this process until $r$ exceeds $m$. Then, we move on to the next voter. We aim to prove that each candidate is fully purchased at the end of the process.
        \item For each violation that we consider in the above process, we claim that $T_j$ does not contain any of the previously purchased candidates. More precisely, if there is some unmet demand with $x>1$ and $\{c_1,\dots,c_{j-1}\}\cap T_j \neq \emptyset$, we can equivalently set $D_j' = D_j \cup (\{c_1,\dots,c_{j-1}\} \cap T_j)$ and view the group $S_j$ as deleting no more than $y+(x-1)$ candidates and having sufficient budget remaining to purchase $1$ candidate from $T_j'= T_j\setminus \{c_1,\dots,c_{j-1}\}$. But now $S_j$ had an unmet demand w.r.t. $T_j'$, which is of smaller size than $T_j$, therefore the algorithm left cutoff $ r= \lvert T_j'\rvert$ and increased $r$ to $\lvert T_j \rvert$ without accomodating this violation, which is the desired contradiction.
        Further, note that since the greedy strong demand rule increases the cutoff $r$, the values $\lvert T_j\rvert $ are weakly increasing in $j$.
        \item To prove that each candidate is fully purchased, assume for contradiction that some $c_j$ is not fully purchased. We first figure out where the budget went that the voters in $S_j$ spent. Consider any voter $i\in S_j$. By the first cutoff $r(i)$ such that $T_j\subseteq A^{r(i)}_i$, it holds that $A^{r(i)}_i \subseteq T_j \cup D_j$. Since voter $i$ does not have sufficient money to fully purchase candidate $c_j$, all her budget goes to $T_j\cup D_j$. This holds for all $i\in S_j$.
        \item Next, we prove that the voters in $S_j$ spent so little on $W\setminus \{c_j\}$ that they must have sufficient budget remaining to purchase $c_j$, the desired contradiction. In more detail, note that voters in $S_j$ cannot fund any candidate $c_u$ with $T_u\not\subseteq T_j \cup D_j$. This is because to purchase a candidate they must see all candidates in $T_u$, but before that, already at cutoff $r(i)$ they broke as hell. 
        Therefore, we count the number of $u\neq j$ such that $T_u\subseteq T_j\cup D_j$. Consider the last index $h$ such that $T_h\subseteq T_j\cup D_j$. We have that $h\ge j$, and by our previous assumption for all $u<h$ with $T_u\subseteq T_j\cup D_j$ we have $c_u\notin T_h$. Since $c_u\in T_j\cup D_j$, and $T_h$ is at least as large as $T_j$, there are only $\lvert  T_j\cup D_j\rvert - \lvert T_h\rvert  \le \lvert  T_j\cup D_j\rvert - \lvert T_j\rvert = \lvert D_j\rvert$ such $u$. If $h=j$, then the $u$ we counted subsume all candidates that $S_j$ can already have paid for. But since by definition $S_j$ has at least budget to pay for $\lvert D_j \rvert+ 1 $ candidates, they have sufficient budget to purchase $c_j$, the desired contradiction. Finally, if $h\neq j$, then to subsume all candidates that $S_j$ can have paid for we add $c_h$ to the count and subtract $c_j$. Therefore, these are still at most $\lvert D_j \rvert$ and we again obtain the desired contradiction.
\end{itemize}

        Clearly, each Strong-PSC committee $W$ can be obtained by some greedy strong demand rule: if the working subcommittee is $U$ of size $<k$ and some set of voters has an unmet strong demand at cutoff $r$ w.r.t. $T$, then since $W$ satisfies strong PSC, there exists $c\in (W\cap T) \setminus U$. Therefore, we can accomodate all unmet demands with candidates in $W\setminus U$ until the working committee contains all of $W$. Afterwards, since $W$ satisfies strong PSC, no further unmet demands exists and the greeddy strong demand rule terminates outputting $W$. \qedhere

\end{proof}

From here on out, the proof proceeds analogously to the one of PSC.
\begin{theorem}\label{thm:strong_PSC_ordered_exchange}
    Strong-PSC satisfies the ordered exchange property.
\end{theorem}
\begin{proof}
    Let $W$ be given. Then, by \Cref{thm:strong-psc-demand}, $W$ is the outcome of a minimal strong demand rule, and we can enumerate its candidates $c_1,\dots,c_k$ in the order in which they were picked by it. If $j\in[k]$ is the first index such that $c_j\notin W'$ for some committee $W'$ satisfying strong PSC, then we can choose a minimal strong demand sequence that starts with $c_1,\dots,c_j$, which is allowed as this is how $W$ is chosen. Then, for each further demand, we claim that we can satisfy it with a candidate from $W'\setminus \{c_1,\dots,c_j\}$, which suffices for the proof as we then end up with a committee $W''$ that is one swap away from $W'$ and satisfies strong SPC. To prove the claim, consider any working set $T$ with $\{c_1,\dots,c_j\} \subseteq T \subseteq \{c_1,\dots,c_j\} \cup W'$. Any unmet strong demand of $T$ has to be met by $W'$, as $W'$ satisfies strong PSC. Therefore, we can swap one candidate in from $W'$ to accomodate for it.
\end{proof}
We immediately obtain the desired corollary.
\begin{corollary}
    Strong PSC is connected. Any two strong PSC committees can be reconfigured using at most $k$ swaps.
\end{corollary}

\tldrbox{%
    \begin{itemize}[leftmargin=*,topsep=0.25em,itemsep=0.18em,parsep=0pt,partopsep=0pt]
        \item PSC satisfies an ordered exchange property (\Cref{thm:PSC_Weak_Exchange}).
        \item PSC is connected, with reconfiguration paths of length at most $k$ (\Cref{cor:psc-connectivity}).
        \item Perfect PSC reconfiguration paths may fail to exist. Deciding whether one exists is NP-complete (\Cref{ex:no-perfect-psc-path} and \Cref{thm:perfect-psc-path}).
        \item We can extend all ideas used for PSC to strong-PSC. This notion can be characterized by minimal \emph{strong} demand rules. Strong-PSC satisfies the ordered exchange property and therefore
        is connected (\Cref{thm:strong-psc-demand} and \Cref{thm:strong_PSC_ordered_exchange}).
    \end{itemize}%
}

\section{Rank-Based Axioms}
We turn our attention to the family of rank-based justified-representation axioms. %First, we show that rank-PJR+ is not connected. 
As a warm up, we first start with a simple example in which rank-PJR+ satisfying committees may be isolated in rank-JR. \Cref{ex:Isolated_Committees} further negatively answers a question of \citet{AGL26a}, who ask whether strong PSC intersected with rank-PJR+ is connected. 
\begingroup
\definecolor{rankprofilecommittee}{HTML}{77AADD}
\definecolor{rankprofilex}{HTML}{EEDD88}
\definecolor{rankprofiley}{HTML}{EE8866}
\definecolor{rankprofileprefix}{HTML}{F2F2F2}
\tikzset{rank profile badge/.style={circle,minimum size=4.65mm,inner sep=0pt,
    font=\small,draw=black!26,line width=0.25pt}}
\newcommand{\rankcandidate}[2]{%
    \mathord{\tikz[baseline=(candidate.base)]{%
        \node[rank profile badge,minimum size=4.1mm,fill=rankprofile#2!87]
            (candidate) {$#1$};
    }}%
}
\begin{example}\label{ex:Isolated_Committees}
    Consider the following profile with $k=3,n=12$, where each row displays a correpsonding ballot type and how often it occurs in the profile.

\begin{center}

% A row takes the ballot count, its vertical position, the candidates
% with their color families.
\newcommand{\rankprofilerow}[3]{%
    \node[multiplicity] at (0.18,#2) {$#1\times$};
    \foreach \candidate/\family [count=\rankindex] in {#3}{%
        \pgfmathsetmacro{\rankx}{0.94+0.93*(\rankindex-1)}%
        \node[rank profile badge,fill=rankprofile\family!87] at (\rankx,#2) {$\candidate$};
        \ifnum\rankindex<9\relax
            \node[rank separator] at (\rankx+0.465,#2) {$\succ$};
        \fi
    }%
}
\begin{tikzpicture}[
    multiplicity/.style={font=\small,inner sep=0pt,text=black!82},
    rank separator/.style={font=\scriptsize,inner sep=0pt,text=black!47},
    heading/.style={font=\normalfont\footnotesize,inner sep=0pt,text=black!67}
]
    \node[heading] at (4.66,1.08) {Rank};
    \foreach \rankindex in {1,...,9}{
        \node[heading] at ({0.94+0.93*(\rankindex-1)},0.64) {\rankindex};
    }
    \draw[draw=black!23,fill=rankprofileprefix,
        rounded corners=0.9mm,line width=0.35pt]
        (0.56,0.36) rectangle (3.16,-4.86);
    \rankprofilerow{1}{0}{a/committee,x_a/x,x_b/x,b/committee,c/committee,x_c/x,y_a/y,y_b/y,y_c/y}
    \rankprofilerow{1}{-0.61}{b/committee,x_b/x,x_c/x,a/committee,c/committee,x_a/x,y_a/y,y_b/y,y_c/y}
    \rankprofilerow{1}{-1.22}{c/committee,x_c/x,x_a/x,a/committee,b/committee,x_b/x,y_a/y,y_b/y,y_c/y}
    \rankprofilerow{1}{-1.91}{a/committee,y_a/y,y_b/y,b/committee,c/committee,x_a/x,x_b/x,x_c/x,y_c/y}
    \rankprofilerow{1}{-2.52}{b/committee,y_b/y,y_c/y,a/committee,c/committee,x_a/x,x_b/x,x_c/x,y_a/y}
    \rankprofilerow{1}{-3.13}{c/committee,y_c/y,y_a/y,a/committee,b/committee,x_a/x,x_b/x,x_c/x,y_b/y}
    \rankprofilerow{3}{-3.82}{x_a/x,x_b/x,x_c/x,a/committee,b/committee,c/committee,y_a/y,y_b/y,y_c/y}
    \rankprofilerow{3}{-4.51}{y_a/y,y_b/y,y_c/y,a/committee,b/committee,c/committee,x_a/x,x_b/x,x_c/x}
\end{tikzpicture}
\end{center}
In this profile, we claim that $W=\{\rankcandidate{a}{committee},\rankcandidate{b}{committee},\rankcandidate{c}{committee}\}$ is isolated in rank-JR while satisfying rank-PJR+, and strong PSC. Therefore, $W$ is also isolated in rank-PJR+ and rank-PJR+ intersected with strong PSC.

One can easily verify that $W$ satisfies PSC, rank-JR, and rank-PJR+. However, verifying strong PSC is more tedious and readers who are not interested in this may skip the following paragraph: To show that $W$ satisfies strong PSC, we use an equivalent formulation of strong PSC. each voter obtains a budget of $\frac kn$ and each candidate $c\in C$ has a price of $1$. Then, some $S\subseteq N$ has a claim to representation by $r$ candidates of $T\subseteq C$ under strong PSC if and only if there exists $D\subseteq C$, $D\cap T= \emptyset$, such that the voters can purchase the removal of all candidates in $D$, after this removal are solid over $T$, and have sufficient budget remaining to purchase $r$ candidates from it into the committee. 
Note that $\frac nk = 4$.  Consider some $S\subseteq N$ that has sufficient budget to purchase one candidate, i.e., $4= \frac nk \le \lvert S \rvert < 2 \frac nk = 8$. Then, $S$ has no budget for deletion remaining, and since $W$ satisfies PSC, any group that is solid before deletions is accomodated for by $W$. Secondly, consider the case that $S$ has sufficient budget to purchase two candidates, i.e., $8= 2 \frac nk \le \lvert S \rvert < 3 \frac nk = 12$, Again, if $S$ chooses to delete no candidate, $S$ is accomodated for due to $W$ satisfying PSC. Therefore, $S$ can choose to delete one candidate. $S$ consists of all but at most four voters. Therefore, 
no matter which candidate is deleted, we argue that $S$ can afterwards only be solid for $r\ge 6$. At least one of the six last voters is contained in $S$, say one ranking the $\rankcandidate{x_w}{x}$ on top. In total, there are $6$ voters ranking the $\rankcandidate{y_w}{y}$ within their top three, and therefore one of these is contained in $S$. Any $T$ they are solid over must therefore contain some $\rankcandidate{x_w}{x}$ and some $\rankcandidate{y_{w'}}{y}$ even after deletion, which is only possible from $r\ge 6$ onwards.
Therefore, these voters rank all undeleted candidates from $\{\rankcandidate{a}{committee},\rankcandidate{b}{committee},\rankcandidate{c}{committee}\}$ in their top $r$, i.e., at least two, and $S$ is therefore accomodated for.  Finally, consider $S= N$. One possibility is that $N$ deletes one candidate and is then eligibel for representation by two candidates, but we already argued that $N$ is then accomodated for. Finally, the only remaining possibility is that the electorate together deletes two candidates, but one of $\{\rankcandidate{a}{committee},\rankcandidate{b}{committee},\rankcandidate{c}{committee}\}$ survives this deletion. Thus, if $S$ is solid over $T$ after the deletion of two candidates, then $T$ contains the remaining candidates and is therefore rewarded accordingly.

Further, we note that $W$ is not the only committee satisfying rank-PJR+ and strong PSC, as, e.g., $\{a, x_a, y_a\}$ can be shown to satisfy both properties.

Finally, we prove that each swap starting from $W$ leads to a violation of rank-JR: for example, for any $w\in W$, $W\setminus \{\rankcandidate{a}{committee}\}\cup\{\rankcandidate{x_w}{x}\}$ violates rank-JR due to the fourth row-voter and the final three voters, which share an approval of $\rankcandidate{y_a}{y}$ for $r=3$. Similarly, $W\setminus \{\rankcandidate{a}{committee}\}\cup\{\rankcandidate{y_w}{y}\}$ violates rank-JR due to the $1$-st row-voter and the three second-to-last row-voters, which all rank $\rankcandidate{x_a}{x}$ at $r=3$ or better. Since the profile is symmetric, we similarly find that any committee of the form $W\setminus \{\rankcandidate{b}{committee}\}\cup\{\rankcandidate{x_w}{x}\}$, $W\setminus \{\rankcandidate{b}{committee}\}\cup\{\rankcandidate{y_w}{y}\}$, $W\setminus \{\rankcandidate{c}{committee}\}\cup\{\rankcandidate{x_w}{x}\}$, $W\setminus \{\rankcandidate{c}{committee}\}\cup\{\rankcandidate{y_w}{y}\}$ violates rank-JR.
\end{example}

\proofideabox{
\Cref{ex:Isolated_Committees} conveys the intuition that it is the most difficult to reconfigure when starting from a committee that is very close to violating rank-JR. In more detail, $\rankcandidate{x_w}{x}$ and $\rankcandidate{y_w}{y}$ almost cause rank-JR violations as the voters who rank $\rankcandidate{x_w}{x}\succ W$ or $\rankcandidate{y_w}{y}\succ W$ are barely fewer than $\frac nk$.
%Then, the removal of a candidate from $W$ can lead to several proportionality violations of the candidates not contained in $W$. 
Then, removing one of $\rankcandidate{a}{committee},\rankcandidate{b}{committee},\rankcandidate{c}{committee}\in W$, say $\rankcandidate{c}{committee}$, leads to some additional voters with ranking $\rankcandidate{c}{committee}\succ \rankcandidate{x_c}{x}$ or $\rankcandidate{c}{committee}\succ \rankcandidate{y_c}{y}$ being better represented by $\rankcandidate{x_c}{x}$ or $\rankcandidate{y_c}{y}$ than $W\setminus \{\rankcandidate{c}{committee}\}$. If we have $k-1$ candidates that function like $\rankcandidate{x_c}{x}$ or $\rankcandidate{y_c}{y}$, then
$W\setminus \{\rankcandidate{c}{committee}\}$ violates rank-JR due to $k-1$ candidates simultaneously, and $k-2$ swaps cannot fix this. Therefore, we can strengthen this example to construct committees that are of very high distance to other rank-JR committees. For this purpose, we will use candidate sets $D^1,\dots, D^{k-1}$ which take the role of $\{\rankcandidate{x_a}{x},\rankcandidate{x_b}{x},\rankcandidate{x_c}{x}\}, \{\rankcandidate{y_a}{y},\rankcandidate{y_b}{y},\rankcandidate{y_c}{y}\}$. 
%To illustrate this, consider some committee $W$ which barely satisfies rank-PJR+ but leaves many voters unrepresented, i.e., some candidates $d_1, d_2,\dots, \notin W$ almost causes a rank-JR violation as the voters who top rank $d_j\succ W$ are barely fewer than $\frac nk$. Then, removing candidate $c\in W$ could lead to some additional voters with ranking $c\succ d_j$ being better represented by $d_j$ than $W\setminus \{c\}$. If $W\setminus \{c\}$ violates rank-JR due to ($k-1$) of these $d_j$ simultaneously, $k-2$ swaps cannot fix this. If we can create a profile in which this problem arises for all $c\in W$ simultaneously, each candidate removal from $W$ would lead to rank-JR violations that can only be accomodated for with $k-1$ candidates outside of $W$.
%We create a committee barely satisfying rank-JR containing only weak candidates. We create further sets of strong candidates $D^j$ which are preferred to $W$ by slightly too few voters to cause rank-JR violations. Any removal of some $c\in W$ will lead to the number of badly represented voters to increas to quota for multiple $D^j$ at the same time, therefore $W$ is isolated in rank-JR, To ensure that all candidates in $W$ equally contribute to $W$ satisfying rank-PJR+, each candidate will be top-ranked for some voters. To ensure that we can work with rank $r = k$, we will only let them rank all but one candidate from $D^j$ above $W$.
}
\endgroup

In fact, the following construction entails that rank-PJR+ committees may be $(k-2)$-isolated. We further show that this bound is tight, i.e., no committee under rank-PJR+ can be $(k-1)$-isolated.

\begin{theorem}\label{thm:isolation}
The following two statements hold:
\begin{itemize}
    \item For each $k\geq3$, there is an instance $(P,k)$ with $m=k^2$ candidates, $n=k(k-1)^2$ voters, and $W\in \rPJRp(P,k)$ such that all committees $W'\neq W$ with $d(W,W')\le k-2$ violate rank-JR. 
    \item For $k\ge 2$ and all instances $(P,k)$ with $\lvert \rPJRp(P,k)\rvert > 1$ and all $W\in \rPJRp(P,k)$, there exists a committee $W'\neq W$ with $W'\in \rPJRp(P,k)$ and $d(W,W')\le k-1$.

\end{itemize}
\end{theorem}
\begin{proof}
Let $k\ge 3$ be given. Set $q= \frac nk = (k-1)^2$.
Instantiate a set of $k$ candidates $W$. Our goal is to create a profile in which $W$ is $k-2$-isolated w.r.t. $\rPJRp$.

Formally, set $D^j= \{d^j_{1}, \dots d^j_{k}\}$. For each $j\in [k-1]$, we create a set $N^j$ of $q-1$ voters ranking $D^j \succ W \succ *$. Formally, for each $c\in W$ and $j\in [k-1]$, we create one voter $v^j_{c}$ ranking $c\succ D^j\setminus \{d^j_j\} \succ W\setminus \{c\} \succ *$.

By construction, $W$ satisfies rank-PJR+: all $d\in C\setminus W$ are of the form $d^j_i$ for some $j\in [k-1]$ and $i\in [k]$. For any $r\in [m]$ and $S\subseteq N$ that is at least $1$-large with $d^j_i \in \bigcap_{v\in S} A_v^r$. If $r\ge 2k-1$, then $W\subseteq A_v^r$ for some $v\in S$, and there can be no $\rPJRp$-violation. Otherwise, $r< 2k-1$. Since $N^j$ contains only $q-1$ voters, each remaining voters in $S\setminus N^j$ can be written as $v^j_c$ for some $c\in W$. Since for each $c\in W$, only $k-1<q$ many such voters exist, whenever $S$ is $\ell$-large, we have that $\lvert \bigcup_{v\in S} A^r_v \cap W\rvert \ge \ell$.

Now, to show that $W$ is $k-2$-isolated, consider any $W'\neq W$ satisfying rank-JR. Our goal is to show that $W'$ has distance at least $k-1$ to $W$. Fix any $c\in W \setminus W'$.Consider the voter groups $S_j = \{v^j_c\} \cup N^j $ for ${j\in [k-1]}$. Indeed, for $r=k$, these voters satisfy $\bigcap_{v\in S_j} A_v^r = D^j\setminus \{d^j_j\}\neq \emptyset$. Further, we have that $\bigcup_{v\in S_j} A_v^r = \{c\}\cup D^j\setminus \{d^j_j\}$, but $c\notin W'$. Therefore, if $W'$ satisfies rank-JR, then $W'\cap D^j\neq \emptyset$ for all $j\le k-1$. Therefore, $d(W,W') \ge k-1$.

To prove that no committee can be $k-1$-isolated under $\rPJRp$, let $W\in \rPJRp(P,k)$ be given such that it is not the only committee satisfying the axiom. Let $W^*\in EAR(P,k)$. If $W^*\neq W$ and $W^*\cap W \neq \emptyset$, the claim holds as $d(W,W^*)\le k-1$. Otherwise, if $W^*\neq W$ but $W\cap W^* = \emptyset$, then remove the last-chosen candidate $c^*_k$ from $W^*$, which was chosen due to voter set $S$ at rank $r(k)$. Since $W$ satisfies rank-JR, especially it must hold that $S$ with rank $r(k)$ and candidate $c^*_k$ does not constitute a rank-JR violation for $W$, and therefore at least one of the voters in $S$ ranks one candidate $c\in W$ at rank $r$ or better. Therefore, we can charge this voter $\varepsilon$ and insert $c$ into the committee $W^*\setminus \{c^*_k\}\cup \{c\}$. By definition this committee satisfies rank-priceability and therefore also rank-PJR+. Finally, if $W= W^*$, we apply that there is some $W'\neq W$ satisfying rank-PJR+. We obtain some committee $W''$ that intersected with both $W^*=W$ and $W'$ is non-empty satisfying rank-PJR+, therefore $W'' \neq W$.
\end{proof}

Further, it is PSPACE hard to determine whether two given committees in an instance are connected in rank-JR.

\begin{theorem}\label{thm:hardness}
Determining whether two given committees are connected in rank-JR is PSPACE-hard.
\end{theorem}
\begin{proof}
We reduce from the 3-CNF reconfiguration problem, which is known to be PSPACE-complete
\cite[Lemma 3.6]{sat}. Formally, we are given a boolean formula $\phi$ consisting of multiple clauses $\phi_1,\dots,\phi_a$ each involving at most three literals of the boolen variables $X= \{x_1,\dots,x_b\}$ connected via or-conjugators, such that a truth assignment $\sigma: X\to \{0,1\}$ is true under $\phi$ iff it is true under all $\phi_j$. Further, we are given two satisfying variable assignments $\sigma^1,\sigma^\infty$ and have to determine whether we can reach assignment $\sigma^\infty$ from $\sigma^1$ by a sequence of satisfying assignments which differ by the previous one in one boolean variable flip. That is, a given instance $(\phi, \sigma^1, \sigma^\infty)$ is a YES instance iff there is a sequence of satisfying assignments $\sigma^1,\dots, \sigma^t$ such that $\sigma^t= \sigma^\infty$, and $\sigma^j$ differs from $\sigma^{j+1}$ by precisely one variable assignment for all $j\in [t-1]$.

\proofideabox{Each truth assignment of the input problem should correspond to a committee in our multiwinner voting instance, such that the truth assignment evaluates to true if and only if the corresponding committee satisfies rank-JR. By construction, a reconfiguration path on which all truth assignments evaluate to true will correspond to a reconfiguration path satisfying rank-JR.}

To construct the multiwinner voting instance, for each $x_i\in X$, instantiate the literal candidates $t_i$ and $f_i$. 
Further, instantiate four candidates $d_1,\dots,d_4$. We set $k= b+4$. Now, for any truth assignment $\sigma$, let 
$W(\sigma) = \{t_i\mid \sigma(x_i) = 1\}\cup \{f_i\mid \sigma(x_i) = 0\} \cup \{d_1,\dots,d_4\}$ be the corresponding committee. Our goal is to construct an instance in which the successful reconfigurations between $\sigma$ and $\sigma'$ corresponds to the successful reconfigurations between $W(\sigma)$ and $W(\sigma')$.

\begin{itemize}
    \item To enforce that all proportional committees contain $t_i$ or $f_i$ for all $i\le b$, let $a+5$ voters (which will by construction equal to $\frac nk$) rank $t_i$ and $f_i$ in the first two places. To prevent, say $f_i$, to trivially meet quota at $r=1$, let $\lfloor\frac {a+5}{2}\rfloor$ of these rank $t_i\succ f_i \dots$ and $\lceil\frac {a+5}{2}\rceil$ rank $f_i\succ t_i\succ \dots$.
    \item Further, instantiate clause candidates $\{c_1,\dots,c_a\} $. Let $a+4$ voters, i.e., one below quota, top rank $c_1\succ \dots \succ c_a$.
    \item Our goal is to enforce that for each clause, one corresponding literal is contained in the committee. Especially, we want each clause candidate to meet quota and to rank the literals contained in $\phi_j$, denote them by $C(\phi_j)$ above $c_j$. For this purpose, for each $\phi_j$, we add one dedicated voter $v(\phi_j)$. This voter ranks $d(\phi_j) \succ C(\phi_j) \succ c_j \succ \dots$. 
    Here, $d(\phi_j)$ is a dummy candidate corresponding to $v(\phi_j)$. It exists to prevent that, accidentally, some $t_i$ or $f_i$ contained in $C(\phi_j)$ meets quota at $r=1$.
    \item So far, since we have four more seats than variables, it could be that we swap out one of the four remaining seats for some clause-candidate $c_j$ without creating rank-JR violations. To prevent this, it suffices to enforce that, apart from the $k-4$ seats reserved for literals, the remaining $4$ committee seats must remain filled with $d_1,\dots, d_4$. For this purpose, we initialize two candidates $u,v$, and create $a+4$ voters (i.e., $\frac nk-1$) to rank $u\succ\dots$ and $a+4$ voters ranking $v\succ\dots$. Now, we add eight voters, one ranking $d_j\succ u$ and one ranking $d_j \succ v$ for each $j\in [4]$. Indeed, taking any $W(\sigma)$ and removing some $d_j$ from it, we cause two rank-JR violations at $r=2$: one for the voters ranking $u\succ \dots$ and $d_j\succ u\succ \dots$, and one for the voters ranking $v\succ \dots$ and $d_j\succ v\succ \dots$.
    \item Indeed, we have created $n = (a+5) b + (a+4) + a + 2(a+4) + 8 = (a+5) b + (a+5) 4 = (a+5) (b+4)$ voters. Therefore, $\frac nk = a+5$, as desired. 
    \item So far, the voter preferences are defined up to different lengths, namely $2$, $a$, $5$, $1$, and $2$. To avoid undesired behavior at these thresholds, we fill all voter rankings with filler-candidates up to rank $\max(a,5)$ such that each filer candidate is unique. To ensure that no unsatisfied rank-JR claims can occur due to ranks $r>L$, we let each voter rank below rank $L$ all remaining candidates from $\{d_1,\dots,d_4\}$ and then complete the rankings arbitrarily. Indeed, the number of filler candidates created is therefore upper bounded by $n a$, which is polynomial in the input size.
\end{itemize}

By design, for any truth assignment $\sigma$, The following claims hold:
\begin{itemize}
    \item $W(\sigma)$ satisfies rank-JR iff $\sigma$ is a satisfying assignment.
    \item Let $W'$ be obtained from $W(\sigma)$ in a single swap, such that $W'$ satisfies rank-JR. Then, $\{d_1,\dots,d_4\}\subseteq W'$ and $\{t_i,f_i\}\cap W' \neq \emptyset$ for all $i\in [b]$. Therefore, $W' = W(\sigma')$ for some (satisfying) assignment $\sigma'$.
\end{itemize}

Therefore, given two satisfiyng assignments $\sigma^1$ and $\sigma^\infty$, the correpsonding committees $W(\sigma^1)$ and $W(\sigma^\infty)$ are connected in rank-JR if and only if the 3CNF reconfiguration instance was a YES instance.
\end{proof}

\begin{remark}\label{rem:rank-pjr-plus-hardness}
    With the same construcion, one can indeed prove that determining whether two committees are connected in rank-PJR+ is PSPACE hard, and that determining whether two committees satisfying rank-PJR+ are connected in rank-JR is PSPACE hard.
\end{remark}

However, we can reconfigure between any two committees satisfying rank-JR if we allow the intermediate committees to satisfy a weaker proportionality notion. A similar statment holds for rank-PJR+. To achieve this, we build on the algorithm of \citet{DFPS25a} for showing that in the approval setting JR is connected in $2$-JR. In their proof, \citeauthor{DFPS25a} constructed a suitable small committee of size $\frac{k}{2}$ satisfying $2$-JR and then showed that by greedily deleting candidates covering the least voters and replacing them by candidates from the new committee, one can connect it to the original committee in $2$-JR.

\begin{theorem}\label{thm:rank-factor-three}
The set rank-JR is connected in 3-rank-JR and rank-PJR+ is connected in 3-rank-PJR+.
\end{theorem}
\begin{proof}
    We first provide  terminology and the idea for obtaining the reconfiguration path, then prove correctness.
    Say for this proof that a subcommittee $T$ is \emph{strong} if $ \lvert T \rvert \le \frac k2$ and  $T$ satisfies 3-rank-JR. 
    Reconfiguration between two committees $W,W'$ containing strong subcommittees $T\subseteq W,T'\subseteq W'$ is simple: starting with $W$, we can replace candidates from $W\setminus T$ with candidates from $T'$ arbitrarily without violating $3$-rank-JR, as $T\subseteq W^t$ for the working committee $W^t$. After at most $\lvert T'\rvert$ replacements, we have $T'\subseteq W^t$. We can then replace all candidates from $W^t\setminus W'$ until we arrive at $W'$ without violating $3$-rank-JR. Therefore, for the proof, it suffices to prove that each $W$ satisfying rank-JR is connected to some $W^*$ containing a strong subcommittee. 
    
    %We show that any committee $W$ satisfying rank-JR is connected to some committee $W^*$ such that there exists $T\subseteq W^*$ of size at most $\frac k2$ such that all completions of $T$ satisfy $3$-rank-JR. 
    %To see why this suffices for proving the theorem statement, assume we want to reconfigure between $W_1$ and $W_2$. By using the above claim, we obtain that $W_1$ is connected to $W_1^*\supseteq T_1$ and $W_2$ to $W_2^*\supseteq T_2$. To prove that $W_1^*$ is connected to $W_2^*$, we can iteratively swap out the candidates from  $W_1^*\setminus T_1$ to input all candidates from $T_2$. Then, once the working committee contains all of $T_1$ and $T_2$ (which is possible as in total they have size at most $k$, we can iteratively remove all candidates from the working committee that are not contained in $T_2$ and instead add in the candidates from $W_2^* \setminus T_2$.

    \proofideabox{Proving that $W$ is connected to a superset of a strong subcommittee requires multiple steps and our argument will require more than $k$ swaps. A simple way to choose strong subcommitees $T$ is by starting from $\emptyset$ and iteratively adding $3$-rank-JR violations with smallest possible rank, until none occurr. However, it is difficult to show that $W$ is connected to such $T$ directly. Instead, we consider intermediate steps: for each $t\le k$, let $W^t\subseteq W$ with $\lvert W^t\rvert = k-t$. Instead of always starting from $\emptyset$, we can start from $W^t$ and add $3$-rank-JR violations to arrive at some subcommittee $W^t \cup D^t$. Then, $W^0 \cup D^0 = W$ and $W^k\cup D^k$ is a strong subcommittee $T$. We now have the simpler task of proving that any completion of $W^t\cup D^t$ is connected to any completion of $W^{t+1}\cup D^{t+1}$ for $0\le t<k$.
    In more detail, we will order the candidates in $W= \{c_1,\dots, c_k\}$ from ``weakest'' to ``strongest'' and remove the weakest ones first by setting $W^t = W\setminus \{c_1,\dots, c_t\}$.}
    
    To prove connectedness of $W$ to some committee containing a strong subcommittee, for each $c\in W$, let $N_c\subseteq N$ denote the set and $n_c$ denote the number of voters who rank $c$ highest among the candidates in $W$. Then, $\sum_{c\in W} n_c = n$. We now enumerate $W$ as $c_1,\dots,c_k$ such that $n_{c_1}\le \dots \le n_{c_k}$ and write $n_j$ instead of $n_{c_j}$ for legibility. We remove candidates in increasing order starting from $c_1$. 
    Formally, let $W^t= W\setminus \{c_1,\dots,c_t\}$. For each $W^t$, we iteratively detect $3$-rank-JR violations at the smallest possible occuring ranks $r_j$ and add candidates $D^t = \{d^t_1, \dots, d^t_{s(t)}\}$ until no violations remain. This yields the candidate set $W^t\cup D^t= (W \setminus \{c_1,\dots, c_{t}\}) \cup D^t$. 
    
    We claim that for all $0\le t < k$, any completion of $W^t\cup D^t$ can be reconfigured to any completion of $W^{t+1}\cup D^{t+1}$, and that these sets are of size at most $k$. For this purpose, it suffices to show that $s(t)\le \frac {t}2$ for all $t$: if this is true, then clearly $\frac k2< k$, but, further, $\lvert W^t \cup D^t\cup W^{t+1}\cup D^{t+1}\rvert \le k-t + s(t)+ s(t+1)\le k-t + \frac {t}2 + \frac {t+1}2 = k +\frac 12$. To prove this bound on $s(t)$, observe that if we remove $c_1,\dots c_t$ from $W$, we have $n_1+\dots+n_t \le t\cdot \frac{n}{k}$. any candidate $d^t_j$ get added due to witnessesing a 3-rank-JR violation of $W\setminus \{c_1,\dots,c_t\} \cup\{d^t_1,\dots,d^t_{j-1}\}$, with some voter set $S$ and some rank $r_j$. As $W$ satisfies rank-JR, strictly more than $2 \cdot \frac nk$ voters from $S$ must be contained in $N_{c_1}\cup\dots\cup N_{c_t}$. Therefore, since $N_{c_1}\cup\dots\cup N_{c_t}$ contains at most $t\cdot \frac nk$ voters and the $d_j$ cannot share voters as the are added for non-decreasing ranks $r_{j'}$, it holds that $2\frac nk\cdot j < t \frac nk$.
    Inserting $j= s(t)$ yields the first desired inequality.

    Since the claim is true, $W= W^0$ can be reconfigured to all supersets of $W^k\cup D^k = D^k$ that are of size $k$. Take $T=D^k$, and any $W^*\supseteq T$ of size $k$. Finally, observe that $\lvert T \rvert = s(k) \le \frac k2$, as desired. 

    For rank-PJR+, we proceed similarly. While for JR, we order and discard the candidates from $W$ depending on how many voters top rank them, for PJR+ we determine this order based on budgets:
    We give each voter a budget of $1$ to spend on candidates, and for each candidate $c\in W$, we set $2\frac nk$ to be the maximum possible budget voters can jointly spent on it. To specify the payments $(w(i,c))_{i\in N, c\in W}$, we start with $r=1$ and let the voters spend as much budget as possible on $A_i^r\cap W$. Formally, initiate $w(i,c)= 0$ for all $i\in N, c\in W$. Then, the spending constraints are $\sum_{i\in N} w(i,c) \le 2\frac nk$ for all $c\in W$, while $\sum_{c\in W} w(i,c) \le 1$ for all $i\in N$. We increase the values $w(i,c)$ under these constraints, until it holds that no voter can spend budget at rank $r$ without exceeding the budget cap imposed on the candidates, i.e., if $\sum_{c\in W\cap A_i^r} w(i,c) < 1$, then $\sum_{v\in N} w(v,c') = 2\frac nk$ for all $c'\in A_i^r\cap W$. If for fixed $r$ we satisfy this constraint, we move on to the next $r$ and increase values $w(i,c)$ until the constraint is satisfied again, and so on. This process terminates after the round with $r=m$, and we then denote the set of candidates in $W$ that are fully fundet via $Q=\{c\in W \mid \sum_{i\in N} w(i,c)= 2\frac nk\}$. Therefore, $W\setminus Q$ consists of the candidates in $W$ for which voter spending does not reach the budget limit of $2\frac nk$.
    We enumerate this set $W\setminus Q = \{c_1,c_2,\dots\}$ by how far each candidate $c_j$ is away from being fully fundet, i.e., for $w_{j} = \sum_{i\in N} w(i,c_j) < 2\frac nk$ we have $w_1\le w_2\le \dots $. We can bound the budget spent on each prefix $c_1,\dots c_s$ with $s\le k -\lvert Q \rvert$: since voters spend $2\frac nk\lvert Q\rvert$ on $Q$ and have a budget of $n$ in total, each prefix of candidates $c_1,\dots, c_s$ satisfies $\sum_{j\le s} w_{j} \le s \frac {n-2\frac nk \lvert Q\rvert} {k - \lvert Q \rvert} \le s\frac nk$.

    Inutitively, the candidates $c_1,\dots, c_{ k-\lvert Q \rvert}$ are the weakest candidates within $W$. We therefore remove these iteratively by setting $W^t = W\setminus \{c_1,\dots,c_t\}$ for each $t\le k-\lvert Q \rvert$. For each $W^t$, we instantiate the working set $D^t = \emptyset$. We scan for $3$-rank-PJR+ violations of $W^t \cup D^t$ and add witnessing candidates with minimal possible rank to $D^t$, until $W^t \cup D^t$ satisfies $3$-rank-PJR+, obtaining $D^t = \{d^t_1,\dots,d^t_{s(t)}\}$. Once more, our goal is to show $s(t)\le \frac t2$, for which we construct a payment scheme $w^t$ from $w$ that pays for $W^t \cup D^t$ by only reallocating budget that is freed from the removal of $c_1,\dots,c_t$. By ordering of the candidates, the freed budget is at most $t \frac nk$, and therefore, if no voter overspends and each candidate costs $2\frac nk$, this proves that $s(t)\cdot 2\frac nk\le t\frac nk$, i.e., $s(t) \le \frac t2$. 
    We construct $w^t$ iteratively. We initiate it by copying $w$ but freeing all budget spent on $c_1,\dots, c_t$, i.e., $w^t=w$ except for $w^t(i,c_j) = 0$ for all $j\in [t]$. Starting from $j=1$ and for each added $d^t_j$, there is a witness of the $3$-rank-PJR+ violation via some voters $S\subseteq N$: we now let $S$ pay for $d_j^t$ and track these payments in $w^t$ such that $\sum_{i\in S} w^t(i,d^t_j) = 2\frac nk$ while guaranteeing no voter overspends. We now prove that this is possible: first recall that $\lvert S \rvert\ge 3 \ell \frac nk$ and there is some $r\in [m]$ such that all voters $i\in S$ have $d^t_j \in A_i^{r}$, but $\lvert (\bigcup_{i\in S} {A_i^{r}}) \cap (W^t\cup \{d^t_1,\dots, d^t_{j-1}\}) \rvert < \ell$.
    Further, consider the set of voters who under $w$ have not spent their entire money at rank $r$, i.e., $S_{<1}=\{i\in S\mid \sum_{c\in A_i^r} w(i,c)< 1\}$. We disregard these and claim that $S_{=1} = S\setminus S_{<1}$ has sufficient budget to pay for $d^t_j$. For this, we first show that $\lvert S_{<1}\rvert < \ell \frac nk$. If $d^t_j\notin W$, then this is clear as otherwise $S_{<1}$ would witness a rank-PJR+ violation of $W$. 
    Otherwise $d^t_j\in W$, then due to $d^t_j\notin W^t$ we have $d^t_j\notin Q$, i.e. under $w$ it is not fully paid for up to rank $r$. Therefore, by construction of $w$, all voters ranking $d_j^t$ at rank $r$ or better have spent all their budget up to this rank, i.e., $S_{<1}=\emptyset$. Thus, $S_{=1}$ contains more than $2\ell \frac nk$ voters in all cases. By definition of $S$, $\lvert (\bigcup_{i\in S} {A_i^{r}})\cap (W^t\cup \{d^t_1,\dots, d^t_{j-1}\}) \rvert < \ell$, hence all voters in $S$ can have spent at most  $2\frac nk (\ell-1)$ on candidates at rank $r$ or better. Further, by definition, the voters in $S_{=1}$ spend no money on candidates outside of the first $r$ ranks in $w$. Therefore, under $w^t$, the same holds true. As their total budget is at least $2\frac nk \ell$ and they spent at most $2\frac nk(\ell-1)$, they have sufficient budget to pay for $d_j^t$.

    Therefore, we can once more show that $\lvert W^t\cup D^t \cup W^{t+1}\cup D^{t+1} \rvert \le k + \frac 12$. By construction, all supersets of $W^t\cup D^t$ satisfy $3$-rank-PJR+, therefore there is a reconfiguration path from $W = W^0\cup D^0$ to \dots{} to any supserset of $W^{k-\lvert Q \rvert} \cup D^{k-\lvert Q \rvert} = Q \cup D^{k-\lvert Q \rvert}$ of size $k$. Finally, set $T = Q \cup D^{k-\lvert Q \rvert}$. To prove that $\lvert T \rvert \le \frac k2$, note that by definition of $Q$, the voters spent a budget of $2\frac nk$ on each candidate from $Q$. This remains true under $w^t$. Further, under $w^t$ the voters spend a budget of $2\frac nk$ on each candidate in $D^{k-\lvert Q \rvert}$. Therefore, a total of $2\frac nk \lvert T \rvert$ is spent on $T$, but the voters have total budget at most $n$. It follows$\lvert T \rvert \le \frac k2$, as desired.
    \qedhere
    
    %Finally, we show that $T$ is of the right cardinality. We observe that $W^{k} = \{d^k_1,\dots, d_{r(k)}^k\}$.
    %Since we add the $d^k_j$ with increasing ranks $r_j$ at which their violations occur, all voters $S_j\subseteq N$ witnessing the 3-rank-JR violation due to $d^k_j$ cannot witness a violation due to some $d^k_{j'}$ for $j'>j$. Since each $S_j$ consists of at least $3\frac nk$ voters and there are $n$ voters in total, we have that $r(k) \le \frac k3$. 
    \end{proof}
 In total, the proof yields a rather involved reconfiguration algorithm which we briefly sketch.
\reconfigalgorithmbox{To connect two rank-JR committees $W_1$, $W_2$ in $3$-rank-JR, we connect $W_1$ to some $W^*_1$ containing a strong subcommittee, and $W_2$ to some $W^*_2$ containing a strong subcommittee, and can trivially connect $W^*_1$ and $W^*_2$. Here, connecting $W_j$ to $W_j^*$ is done in multiple steps. We first order the candidates in $W_j$ based on how many voters they represent. For each $s$ starting from $1$, we determine committees $W^s$ containing $W_j \setminus \{c_1,\dots, c_s\}$ by greedily adding candidates causing 3-rank-JR violations. Then we reconfigure from $W_j$ to $W^1$ to $W^2$ to $\dots$ to $W_j^*$,
}

How small can we choose the parameter while still guaranteeing that a reconfiguration path exists? We are able to show that no factor smaller than $2$ can guarantee reconfiguration, leaving the optimal factor as an open problem somewhere between $2$ and $3$. 
\begin{proposition}\label{prop:rank-factor-lower-bound}
    For any $\alpha<2$, there exists an instance $(P,k)$ and two committees $W,W'$ satisfying rank-PJR+ that are not connected in $\alpha$-rank-JR.
\end{proposition}
\begin{proof} We first illustrate the intuition, then provide a formal construction.
    \proofideabox{
    As already established for the proof idea of \Cref{thm:isolation}, it is difficult to reconfigure when starting from a committee almost violating rank-JR. There, we have one fewer than $\frac nk$ voters who top rank some $d^j\notin W$, such that the deletion of $c$ with one voter ranking $c\succ d^j$ leads to a rank-JR violation caused by $d^j$.
    For this proof, we require $\alpha \frac nk$, i.e., more than $\frac nk$ voters prefering $d_j$ over $W\setminus \{\dots\}$ for a violation of $\alpha$-rank JR. For this purpose, we may have to remove more candidates from $W$ to have complaints of multiple $d_j$ that are not simultaneously satisfiable, but the idea remains the same. For this purpose, we partition $N$ into $N^1, N^2$, each consisting of blocks of voters. $N^1$ approves of block candidates which are supported by slightly less than $\frac nk$ voters. We further have connecting candidates, which connect blocks of the two halves but are approved by almost twice as many voters. The idea is now to let $W$ contain only block candidates, and show that for some number of removed block candidates, a rank-JR violation must occur.
    }
    Formally, we define the instance $(P,k)$ as follows:
    Consider any target quota $q\in \mathbb N$, $q\ge 5$. We set $k= (q-2) (q-1)$.
    We instantiate $N$ as two groups of voters. 
    \begin{itemize}
        \item $N^1$ consists of blocks $N^1_1,\dots, N^1_k$, each $N^1_j$ is of size $q-1$ and top-ranks a designated block-candidate $b_j$, forming the set of block candidates $B$.
        \item The second group $N^2$ consists of $k$ voters grouped into $q-1$ blocks of size $q-2$: $N^2_1,\dots, N^2_{q-1}$. We now instantiate connecting candidates $\overline C$, such that for all $N'_1\subseteq N^1$, $N'_2\subseteq N^2$ with $\lvert N'_1\rvert = \lvert N'_2\rvert =  q-2$, there is a designated candidate $\overline c_{N'_1,N'_2}$. Each voter $i\in N^1$ ranks at the top of her preferences the candidate $b_j$ with $ i\in N^1_j $, followed by the set of candidates $\{\overline c_{N'_1},N'_2\mid i\in N'_1\}$, and similarly each voter $i\in N^2$ ranks at the top of her preferences the set of candidates $\{\overline c_{N'_1,N'_2}\mid i\in N'_2\}$.
        \item In more detail, since $N^2_j$ is of size $q-2$, we can let the voters in each $N^2_j$ share the same top-ranked candidate: fix some $S^*\subseteq N^1$ of size $q-2$ and, for each $i\in N^2_j$, let $i$ top-rank $\overline c_{S^*,N^2_j}$. Further, note that by definition of $k$, $n = (q-1)k +  (q-1)(q-2) = qk$, and therefore by design our instance has quota $q = \frac nk$.
        \item The voters in $N^1$ and $N^2$ so far have different prefix-lengths $L'$ and $L$, where $L'<L$. For the shorter prefixes, we fill up the slots with \emph{filler candidates} unique to each voter, such that all prefixes so far are of length $L$, and no filler candidate is approved by more than one voter at rank $L$ or better.
        \item We now can already design the committees $W$, $W'$ between which we want reconfiguration to be impossible: set $W= \{b_1,\dots,b_k\}$ as the set of block candidates, and $W'=\{b_1,\dots,b_{k-(q-1)}\} \cup \{\overline c_{S^*,N^2_1},\dots, \overline c_{S^*,N^2_{q-1}}\} $ as a set in which we replace $q-1$ block candidates with the top-ranked connecting candidate of each $N^2$-subgroup.
        \item To make sure that $W$, $W'$ both satisfy rank-PJR+ at ranks $r>L$, we let the voters in $N^1$ rank the so far unranked candidates among $\{\overline c_{S^*,N^2_1},\dots, \overline c_{S^*,N^2_{q-1}}\}$ next, and then complete their rankings arbitrarily. Similarly, we let the voters in $N^2$ rank immediately below rank $L$ the candidates $\{b_1,\dots, b_{k-(q-1)}\}$, below this the remaining $b_j$, and then complete their rankings arbitrarily.
    \end{itemize} 

    We claim that $W$, $W'$ satisfy rank-PJR+.
    First, consider $W$. If $S\subseteq N^1$ is of size $\ell q$, then since in $N^1$ each $b_j$ is top-ranked by $q-1$ voters, the voters in $S$ top-rank at least $\ell$ different candidates $b_j\in W$. Hence, $S$ cannot witness a rank-PJR+ violation at any $r\ge 1$ as $\lvert (\bigcup_{i\in S} A_i^r)\cap W\rvert \ge \lvert (\bigcup_{i\in S} A_i^1) \cap W \rvert \ge \ell$. 
    Now, consider  the case that there exists $i\in S\cap N^2\neq \emptyset$. 
    Recall that after rank $L$, $i$ ranks all candidates of $W$. Therefore, for any $r\ge L+k$, $W \subseteq A^r_i $ and $i$ cannot be part of a violation. Now, consider $r< L + k$. At these ranks, any candidate $c\notin W$ is approved by at most $q-2$ voters from $N^2$. Therefore, if in total $\lvert S \rvert \ge \ell q$, then $\lvert S \cap N^1 \rvert > (\ell-1) q +1 $. Each $b_j$ is approved by $q-1$ voters. By pigeonhole principle,  $S$ top-ranks at least $\frac {(\ell-1) q + 1} {q-1} = \frac {\ell q -q  + 1} {q-1}=  \frac {(q -1) \ell + \ell -q  + 1} {q-1} = \ell + \frac {\ell}{q-1}-1>\ell-1$ many candidates from $W$. Next, consider $W'$. Analogously, we can argue that any $S\subseteq N^2$ on its own cannot witness a rank-PJR+ violation of $W'$ due to the voters' top ranks. When  $S\cap N^1\neq \emptyset$, a slightly more involved case distinction ensures that the remaining voters $S\cap N^2$ still approve of sufficiently many candidates to prevent a rank-PJR+ violation.

    Further, we cannot reconfigure them while guaranteeing $\alpha$-rank-JR:
    If we have some reconfiguration path $W^1,\dots,W^r$ between the two committees, then some $W^t$ must contain precisely $q-2$ non-block candidates. 
    Consider $N^1$. We claim that at least $q-2$ voters satisfy $i\in N^1$, $A_i^L\cap W^t = \emptyset$. We call this set $S^1$.
    Since $W^t$ contains at most $k-(q-2)$ block candidates, the subcommittee $W^t\cap\{b_1,\dots,b_k\}$ leaves at least $(q-2) (q-1)$ voters from $N^1$ uncovered. The remaining candidates in $W^t$ can cover at most $(q-2) (q-2)$ of these uncovered voters, proving the claim. Similarly, consider $N^2$ and the set of voters $S^2=\{i\in N^2\mid A_i^L \cap W^t = \emptyset\}$. Since $W^t$ contains $q-2$ non-block candidates, $W^t \setminus \{b_1,\dots,b_k\}$ can cover at most $(q-2)(q-2)$ voters from $N^2$. Further, note that the candidates $\{b_1,\dots,b_k\}$ are not approved by any voters in $N^2$, leaving at least $(q-2)$ from $N^2$ without any representation in $W^t$ from their top $L$ candidates.

    In total, we can pick subsets $N'_1\subseteq S^1$, $N'_2\subseteq S^2$, each of size $q-2$. Then, $S=N'_1\cup N'_2$ consists of $2q-4$ voters and all $i\in S$ satisfy $\overline c_{N'_1,N'_2}\in A_i^L$. Therefore, they witness an $\alpha$-rank-JR violation for all $\alpha \le \frac {(2q-4)}{q} = 2-\frac 4q$. Therefore, for any $\alpha<2$, we can choose $q$ large enough and obtain a profile in which reconfiguration between $W$, $W'$ is not possible in $\alpha$-rank-JR, despite $W$, $W'$ satisfying rank-PJR+. 
\end{proof}

\tldrbox{%
    \begin{itemize}[leftmargin=*,topsep=0.25em,itemsep=0.18em,parsep=0pt,partopsep=0pt]
        \item A rank-PJR+ can be heavily isolated, i.e., $k-1$ swaps away from the nearest other rank-JR committee (\Cref{thm:isolation}).
        \item Deciding whether two committees are connected in rank-JR or rank-PJR+ is PSPACE-hard. This even holds if the start and endcommittee satisfy rank-PJR+ while we ask for connectedness in rank-JR (\Cref{thm:hardness} and \Cref{rem:rank-pjr-plus-hardness}).
        \item Rank-JR committees are connected in $3$-rank-JR. Rank-PJR+ committees are connected in $3$-rank-PJR+ (\Cref{thm:rank-factor-three}).
        \item For no $\alpha<2$ is it true that on all instances, rank-PJR+ is connected in $\alpha$-rank-JR (\Cref{prop:rank-factor-lower-bound}). 
    \end{itemize}%
}

\section{Expanding Approvals Rule}
The previous section shows that we may not always be able to reconfigure between two rank-PJR+ committees while maintaining $\alpha$-rank-JR for any $\alpha<2$. {We can use this structural result to quantify how strong the rank-PJR+ guarantee is that they give: intuitively, the disconnectedness result uses two committees that include weaker candidates than necessary. Hence, rules outputting ``strong'' rank-PJR+ satisfying committees may be able to provide better connectedness bounds. In this sense, do the proposed rules indeed output stronger committees than the set of rank-PJR+ committees?}  
%are we able to improve connectedness by restricting our attention to intuitively strong committees within rank-PJR+? 

To address this question, we turn to the \emph{expanding approvals rule (EAR)} of \citet{AzLe20a}. This rule is, essentially, the only known natural rule to satisfy rank-PJR+. To formally define EAR, we intialize our committee $W = \emptyset$ and rank $r = 1$. We further assign each voter $i \in N$ a budget $b_i = 1$. Then iteratively check whether there is a candidate $c \notin W$ such that $\sum_{i \in N_r(c)} b_i \ge \frac{n}{k}$. If there is, we select any such candidate, add it to $W$, and reduce the budgets of voters in $N_r(c)$ by a total of $\frac{n}{k}$. If there is no such candidate we increase $r$ by one. 
%As an extension of our rank-PJR+ results, we consider the expanding approvals rule (EAR) of \citet{AzLe20a}. EAR is essentially the only known natural rule to satisfy rank-PJR+. In the rule, we intialize our committee $W = \emptyset$ and rank $r = 1$. We further assign each voter $i \in N$ a budget $b_i = 1$. Then iteratively check whether there is a candidate $c \notin W$ such that $\sum_{i \in N_r(c)} b_i \ge \frac{n}{k}$. If there is, we select any such candidate, add it to $W$, and reduce the budgets of voters in $N_r(c)$ by a total of $\frac{n}{k}$. If there is no such candidate we increase $r$ by one. 
We denote by $\mathrm{EAR}(P)$ the set of all committees in $P$ that can be constructed by the expanding approvals rule. %It is known that any committee in $\mathrm{EAR}(P)$ satisfies rank-PJR+. 

For approval-based voter preferences, \citet[Theorem~4.5]{DFPS25a} were able to show that a large class of rules indeed chooses committees of high quality in this sense. I.e., they show that their studied rules choose committees connected within justified representation (JR), the approval analogon to rank-JR. Indeed, a natural approval-based variant of EAR for approval preferences lies in this class, and therefore this approval-based variant produces committees that are connected in JR. Contrary to this positive approval-based result, the following result entails that EAR may be disconnected in rank-JR for linear voter preferences. 
\proofideabox{The proof, in principle, follows a construction of \citet[Example~2]{DFPS25a}: there, voters form a $k$ by $k$ grid. The committees consists of $k$ row-candidates, which are approved by the voters in their corresponding row; and $k$ column-candidates, which are approved by the voters in their corresponding column. The goal is to reconfigure between the committee consisting of row-candidates and the committee consisting of column-candidates. No matter in which order we swap candidates, at some point, by reordering of the rows and columns, we wlog can see that the upper left quadrant of voters does not approve of any candidate in the committee.These voters are then free to potentially witness a violation. The idea of the following proof hence is to convert the approval ballots of that instance into linear orders. This requires ``balancing the ranks'' with additional candidates such that potential rank-JR violations only occurr at the desired ranks.}

%To convert the approval ballots into linear orders, some additional candidates are required to pad the instance and ``balance the ranks''. 
\begin{theorem}\label{thm:ear-disconnection}
    There exists an instance $P$ in which $\mathrm{EAR}(P)$ is disconnected in the set of $\frac{20}{19}$-rank-JR committees.
\end{theorem}
\begin{proof}
     Our instance consists of $n = 38$ voters and has $k = 8$. Thus $\frac{n}{k} = \frac{19}{4}$ and in particular, $\frac{20n}{19k} = 5$. Hence, for our (eventual) $\frac{20}{19}$-rank-JR violation it is sufficient to find $5$ deviating voters. 

     As for our candidates, first, just as \citet{DFPS25a} we add $10$ \emph{grid candidates}, five row candidates $r_1, \dots, r_5$ and five column candidate $c_1, \dots, c_5$. Then, we for each $i \in [5], j \in [4]$ we add a \emph{helper candidate} $h_{i,j}$, for each $i \in [6]$ we add a \emph{filler candidate} $f_i$ and finally, three \emph{trash candidates} $x,y,z$.

     Finally, as for our preferences, we add:
     \begin{itemize}
         \item For each $i \in [5], j \in [5]$ if $i + j$ is even we add a voter with preference 
         \[
         r_i \succ c_j \succ h_{j,1} \succ h_{j,2} \succ h_{j,3} \succ h_{j,4} \succ x \succ y \succ z \succ \cdots
         \]
         and if $i + j$ is odd we add a voter with preference 
         \[
         c_j \succ r_i \succ h_{j,1} \succ h_{j,2} \succ h_{j,3} \succ h_{j,4} \succ x \succ y \succ z \succ \cdots.
         \]
         \item For each $j \in [4]$ we add three voters with preference 
         \[
         h_{1,j} \succ h_{2, j} \succ h_{3,j} \succ h_{4,j} \succ h_{5,j} \succ f_j \succ x \succ y \succ z \succ \cdots
         \]
         \item One voter with preference 
         \[
         f_1 \succ f_2 \succ f_3 \succ f_4 \succ f_5 \succ f_6 \succ x \succ y \succ z \succ \cdots.
         \]
     \end{itemize}
     We first claim that $W_r = \{r_1, \dots, r_5, x,y,z\}$ and $W_c = \{c_1, \dots, c_5, x,y,z\}$ are both EAR committees.

     To see this, consider the following execution of EAR, without loss of generality for $W_r$. First, we note that to afford a candidate we need at least $\frac{19}{4} > 4$ voters. Hence, for rank $r = 1$ no candidate is affordable. However, for rank $r = 2$ every row and every column candidate becomes affordable, since every such candidate is ranked in the top $2$ by five voters. Hence, we can buy every row candidate and leave every voter ranking this row candidate with a budget of $1 - \frac{19}{4\cdot 5} = \frac{1}{20}$. Now up to rank $7$ every helper candidate gets at most a budget $3 + 5 \cdot \frac{1}{20} = \frac{13}{4} < \frac{19}{4}$, while each filler candidate has at most $4$. Thus, up to rank $7$ no further candidate gets bought. For rank $7$, however, every voter can buy candidate $x$, then for rank $8$ everyone can buy $y$, and finally everyone can buy $z$ for rank $9$. Hence, $W_r$ is an EAR committee. The same also holds for $W_c$ by symmetry. 

     Next, we will show that every committee satisfying $\frac{20}{19}$-rank-JR with four selected row candidates must include $x$ while every committee satisfying $\frac{20}{19}$-rank-JR with three selected row candidates must exclude $x$. Hence, $W_r$ and $W_c$ are not connected in $\frac{20}{19}$-rank-JR, as after going from four to three row candidates one would additionally need to swap out $x$.

     First, let $W$ be a committee satisfying $\frac{20}{19}$-rank-JR containing exactly four row candidates. First, we note that $W$ needs to contain a column candidate as otherwise the five voters corresponding to that row would constitute a $\frac{20}{19}$-rank-JR violation at rank $2$. Now, consider rank $7$. Of the non-row candidates, each column candidate can represent at most one voter, each helper candidate can represent at most four voters and each filler candidate can represent at most four voters. Since, we have to include at least one column candidate, the number of unrepresented voters at rank $7$ is at least $18 - 1 - 3 \cdot 4 = 5$ (where $18$ is the total number of voters who are not represented by the four row candidates). Thus, in order for these $5$ voters not to have a $\frac{20}{19}$-rank-JR violation with candidate $x$ this candidate needs to be on the committee. 

     Second, let $W$ be a committee satisfying $\frac{20}{19}$-rank-JR containing exactly three row candidates. We first note that we need to select at least one column candidate again. Therefore, we can select at most $4$ other candidates. However, these four slots are reserved for candidates not equal to $x$: if we do not include all five column candidates, then for each $j\in [4]$, we claim that one of $h_{1,j},\dots, h_{5,j}, f_j$ must be included in the committee. Namely, consider any column $i$ such that $c_i\notin W$. There are two voters representing the two not included rows and column $i$. Both have $h_{1,j},\dots, h_{5,j}$ in their top six, as well as the three voters top-ranking $h_{1,j},\dots, h_{5,j}$. For these not to cause a  $\frac{20}{19}$-rank-JR violation at rank $r=6$, we have to include one of  $h_{1,j},\dots, h_{5,j}, f_j$ in $W$.

     Hence, the committees $W_r$ and $W_c$ are not connected in $\frac{20}{19}$-rank-JR. 
\end{proof}

However, despite this negative result we show that the set of EAR outcomes is always connected in $\frac{3}{2}$-rank-PJR+. This beats the lower bound for general rank-PJR+ committees, which are only connected in $2$-rank-PJR+. Therefore, the result indicates that EAR committees are indeed of higher quality than arbitrary rank-PJR+ committees.

To prove connectedness, we will use a slightly modified version of EAR which we refer to as $\frac 32$-EAR: we again start with an empty committee $W = \emptyset$, rank $r = 1$, and budget $b_i = 1$ for every voter $i \in N$. Now, for each affordable candidate $c \notin W$, we can either buy $c$ as in EAR or we can decide to not buy $c$ and immediately increase $r$ to $r+1$ if $W$ satisfies $\frac{3}{2}$-rank-PJR+ up to rank $r$.\footnote{Because it makes a following proof easier to handle, we let this algorithm terminate not after we obtained $k$ candidates, but only after $r$ increased to $m+1$. This does not affect the runs of the algorithm at all.}
We call this version of EAR $\frac{3}{2}$-EAR. First, it is obvious that every EAR committee is also an $\frac{3}{2}$-EAR committee. Next, we show that all outcomes of $\frac{3}{2}$-EAR are indeed connected.

\begin{lemma}
    Every outcome in $\frac{3}{2}$-EAR is connected in $\frac{3}{2}$-EAR.
\end{lemma}
\begin{proof}We first provide the proof idea, then the full argument.
    \proofideabox{The idea is that, given any two possible runs of $\frac 32$-EAR, these have a first time step at which they diverge. If this time step is sufficently late, then both committees already contain at least $k-1$ common candidates and are trivially connected. We can use this fact inductively and compare runs that diverge at early time steps to runs that diverge at a later time step. We know that these runs that diverge later are connected and conclude that the runs that diverge one step earlier must be connected, too.}

    Assume that during the execution of $\frac{3}{2}$-EAR the currently chosen working subcommittee is $W$ and rank $r$. We claim that all completions of $\frac{3}{2}$-EAR (which we will just call completions for this proof) starting from this committee and rank are connected. We will do so using strong induction over $\lvert W\rvert + r$. 
    If $\lvert W\rvert + r = k+m$, we only have one possible committee and thus, the set is connected. More generally, if $\lvert W \rvert \ge k-1$, trivially all completions are connected by at most one swap.

    Now let any working subcommittee $W$ and rank $r$ be given such that $W$ contains less than $k-1$ candidates. We may assume that for any $W'$ and $r'$ that arise during some $\frac 32$-EAR run with $\lvert W'\rvert + r' > \lvert W\rvert + r$, its completions are connected.
    
    \begin{itemize}
        \item First, assume that $W$ satisfies $\frac{3}{2}$-rank-PJR+ up to rank $r$ and take any payment system $\lambda$ that leads to the selection of $W$ until this point. Our proof is to show that each completion of this run is also a completion of a run from committee $W$ at rank $r+1$. We then can apply the induction hypothesis and immediately obtain that all completions $W^*$ of the run from $W$ at rank $r$ are connected.
    To prove this, note for any affordable candidate $c$ that could be added to $W$ at rank $r$, the number of supporters at rank $r$ or higher remain supporters at rank $r+1$ or higher. Further, voter budgets do not change by simply going from $r$ to $r+1$. Therefore, take any $W^*$ that completes the run starting from $W$ at rank $r$ under $\frac 32$ EAR. Denote by $W'$ the subcommittee resulting form $W$ after purchasing all candidates at rank $r$ that this run purchases. Then, the next valid state of the algorithm is to go from $W'$ considering rank $r$ to $W'$ considering rank $r+1$. Starting from the state $W$ at rank $r$, we can instead immediatley increase $r$ to $r+1$ and at rank $r+1$ perform all these purchases with the same voter spendings. This run contains the state where $W$ is considered at rank $r+1$, and later the state where $W'$ is considered at rank $r+1$, with the exact same payment systems. Now we can use that for obtaining $W^*$ there exists a valid completion of this run.
    \item Now, on the other hand, assume that $W$ does not satisfy $\frac{3}{2}$-rank-PJR+ due to candidate $c\notin W$ and let $a \notin W$ be a (possibly different) candidate such that $W \cup \{a\}$ is affordable at rank $r$. We will show that there is some completion of $W\cup\{c\}$ that is connected to some completion of $W \cup \{a\}$. some feasible payment system, $W\cup\{a,c\}$ is also affordable at rank $r$ this is obvious. Otherwise assume that $W\cup\{a,c\}$ is not affordable. Since the ``approvers'' of $c$ had a budget of at least $\frac{3}{2}\frac{n}{k}$ before $a$ got bought and less than $\frac{n}{k}$ after $a$ got bought, there has to be an overlap of more than $\frac{n}{2k}$ in the available money. In the price-system for $W\cup\{c\}$ spend this money on $c$ while choosing the remaining money arbitrarily. Thus, the difference in which voters spent money between $W \cup \{c\}$ and $W \cup \{a\}$ is at most $\frac{n}{2k}$. Now, we complete $W \cup \{a\}$ as follows: if there is a candidate $c'$ that is currently unselected in both runs and whose approvers at rank $r'$ have at least $\frac{3}{2}\frac{n}{k}$ we buy this candidate and charge the money in such a way that the difference is still at most $\frac{n}{2k}$. Then, this candidate is also affordable in the completion of $W \cup \{c\}$. Otherwise, we wlog must purchas $a$ in the run starting from $W\cup\{c\}$. Then, the only issue that may arise is that the run starting from $W\cup \{a\}$ next purchases a candidate $d$ that the other run cannot purchase. In this case, we define the payment for $d$ in the $W\cup \{a\}$ run as follows: consider voters $i$ who witness the $\frac 32$-rank-PJR+ violation of $W\cup \{a\}$ through $d$. If in the $W\cup \{c\}$ run, voter $i$ pays $p_i$ for $a$, we set the payment for $d$ to $\min{p_i,b_i}$ in the $W\cup \{a\}$ run. Here, $b_i$ denotes her remaining budget in the $W\cup \{a\}$ run. Similarly to the previous argument, we can show that such payments are always possible, and we therefore shifted $a' = d$ and can continue like in the previous case.
    Hence, by repeating this argument, we can complete both in such a way that the only difference is only one candidate, after which they are at most a swap away.
    \end{itemize}
    
    %any possible completion starting from $W \cup \{c\}$ with rank $r$ is also a completion starting from $W$ with rank $r+1$. Since by induction all those completions are connected, also all completions of $W$ with rank $r$ are connected. 

    Then, finally, the connectiveness follows by induction.
\end{proof}

This immediately yields the desired corollary.
\begin{corollary}\label{cor:ear-connectivity}
    EAR is connected in $\frac 32$-rank-PJR+.
\end{corollary}

\iffalse 
For this proof, we will use the concept of a price-system \citep{PeSk20a, BrPe23a}. Let $W \subseteq C$ be a set of candidates. Given a rank $r \in [m]$ a rank-$r$ price-system for $W$ is a function $p \colon N\times W \to [0,1]$ such that 
\begin{itemize}
    \item $p(i,c) > 0 \Leftrightarrow c \in W$ for every $c \in C$ and $i \in N$;
    \item $p(i,c) > 0 \Rightarrow \mathrm{rank}(i,c) \le r$ for every $c \in C$ and $i \in N$;
    \item $\sum_{c \in C} p(i,c) \le 1$ for every $i \in N$;
    \item $\sum_{i \in N} p(i,c) = \frac{n}{k}$ for every $c \in W$.
\end{itemize}
This is equivalent to a standard price-system in the approval-based committee voting instance in which every voter approves their top-$r$ candidates. Following \citet{DoPe24a} if such a price-system exists, we say that $W$ is \emph{rank-$r$ affordable}.

\begin{theorem}
    For every instance $P$ the set $\mathrm{EAR}(P)$ is connected in $\frac{3}{2}$-rank-PJR+.
\end{theorem}
\begin{proof}
    
\end{proof}
\fi

The analysis of EAR through the lens of reconfiguration gives us an interesting objective for designing new rules satisfying rank-PJR+. There could be rules which select stronger rank-PJR+ satisfying committees than EAR. Note that for a rule that only outputs one committee on each profile, there trivially cannot be two committees that are disconnected. Therefore, we add a minimal fairness requirement to rule out such trivial answers to the following question.
\openquestionbox{Does there exist an anonymous and neutral rule satisfying rank-PJR+ such that it is always connected in rank-PJR+?} 
%We pose this as an open problem for future work.}
%C: I moved EAR closer to the rank-PJR+ section, but we can revert that back if you find it better the other way round.

%We note that the natural generalization of EAR to approval preferences would satisfy the sufficient condition for \citet[Theorem~4.5]{DFPS25a}. Hence, when restricted to approval-preferences EAR is connected in the set of JR committees. We first show that this does not extend to ordinal preferences and that EAR might be disconnected in $\frac{20}{19}$-rank-JR. The proof, in principle, follows the grid idea of \citet[Example~2]{DFPS25a} with some additional candidates to pad the instance and ``balance the ranks''.

\tldrbox{%
    \begin{itemize}[leftmargin=*,topsep=0.25em,itemsep=0.18em,parsep=0pt,partopsep=0pt]
        \item The proofs of the previous section convey the intuition that reconfiguration is difficult from committees that almost violate proportionality. For each sufficiently rich subset of rank-PJR+ committees $X$, the optimal factor $\alpha^*$ for which $X$ is connected in $\alpha^*$-rank-PJR+ may be seen as a more fine-grained indicator for how robustly the committees contained in $X$ satisfy rank-PJR+.
        \item EAR is not connected in ($\frac{20}{19}$-)rank-JR on some instances (\Cref{thm:ear-disconnection}).
        \item EAR is connected in $\frac{3}{2}$-rank-PJR+ (\Cref{cor:ear-connectivity}).
    \end{itemize}%
}

\section{Local Stability}

Finally, we study local stability \citep{AEF+17a}. In this section, for a voter $i \in N$ and committee $W$ we denote by $\Top(i, W)$ the candidate in $W$ ranked the highest by $i$. For $\alpha \ge 1$ and $q \in [m]$ we say that given committee of size $|W| = q$ is \emph{$(\alpha, q)$-locally stable} if there is no $S \subseteq N$ and $c \notin W$ with $\lvert S\rvert \ge \alpha \frac{n}{q}$ and $c \succ_i \Top(i,W)$ for every $i \in S$. If $q$ is our original committee size $k$ we just write that the committee is $\alpha$-locally stable. It is known that a $(2-\varepsilon)$-locally stable committee might not exist (for every $\varepsilon > 0$), while one can always find a $(5.1 + \varepsilon)$-locally stable committee \citep{JMW20a, SoNg26a}. For our given instance, we let $\gamma \ge 1 $ be a value such that for every $q \in [k]$ and every $N'\subseteq N$, there always exists a $(\gamma, q)$-locally stable committee of size $q$ in our instance restricted to voters in $N'$. Using this, we can now show that we can always connect two approximately locally stable committees. 

\begin{lemma}
    Let $\alpha \ge 1$, $W$ be an $\alpha$-locally stable, and $H$ be a $(\gamma, \lceil \frac{k}{2}\rceil)$-locally stable committee of size $\lvert H\rvert = \lceil \frac{k}{2}\rceil$. Then $W$ is connected to a committee $W' \supseteq H$ of size $k$ via $\alpha + 2\gamma$-locally stable committees. \label{lem:half_local}
\end{lemma}
\begin{proof} We briefly state the proof strategy, then provide the rigorous argument.
     \proofideabox{We again follow the proof idea of \citet{DFPS25a} for their JR reconfiguration algorithm. Namely, to find this path, we greedily delete candidates that cover the least amount of voters and replace them with candidates that cover many voters.}

     To do this, enumerate $W = \{c_1, \dots, c_k\}$ such that for any $j \in [k-1]$ we have $\lvert \{i \in N \colon \Top(i,W) = c_j\}\rvert \le \lvert \{i \in N \colon \Top(i,W) = c_{j+1}\}\rvert$, that is the candidates are ordered by how many voters rank them top among $W$. We denote by $W_j = W \setminus \{c_1, \dots, c_j\}$ and let $N_j = \{i \in N\mid \Top(i,W) \notin W_j\}$ be the voters whose top-choice is among the first $j$ candidates. Since these candidates are ordered, we know that $\lvert N_j\rvert \le j \frac{n}{k}$. Further, by our assumption, we know that there must exist a set $C_j \subseteq C$ of size $\lvert C_j\rvert = \lceil \frac{j}{2}\rceil$ that is $(\gamma, \lceil \frac{j}{2}\rceil)$-locally stable, when restricted to $N_j$. 

     As our basic sequence of subcommittees we choose $W_1 \cup C_1, W_2 \cup C_2, \dots, W_k \cup C_k$. We note that $\lvert W_j \cup C_j\rvert \le k - j + \lceil \frac{j}{2}\rceil \le k$ and that $\lvert W_j \cup C_j \cup C_{j+1}\rvert \le k - j + \lceil \frac{j}{2}\rceil + \lceil \frac{j+1}{2}\rceil \le k+1$. Hence, we can connect each committee containing $W_j \cup C_j$ to a committee containing $W_{j+1} \cup C_{j+1}$ exclusively via committees also containing $W_j \cup C_j$. 

     It remains to show that each $W_j \cup C_j$ is $\alpha + 2\gamma$-locally stable. To see this, let $c \notin W_j \cup C_j$. Since $W_j$ is $\alpha$-locally stable at most $\alpha \frac{n}{k}$ of the voters in $N \setminus N_j$ prefer $c$ to $W_j \cup C_j$. Further, since $C_j$ is $(\gamma, \lceil \frac{j}{2}\rceil, N_j)$-locally stable at most $\gamma \frac{\lvert N_j\rvert}{\lceil j/2\rceil} \le \gamma \frac{j}{\lceil j/2\rceil} \frac{n}{k} \le 2\gamma \frac{n}{k}$ voters among $N_j$ prefer $c$ to $W_j \cup C_j$. Hence, at most $(\alpha + 2\gamma)\frac{n}{k}$ voters in total prefer $c$ to $W_j \cup C_j$ and thus, $W_j \cup C_j$ is $(\alpha + 2\gamma)$-locally stable.
\end{proof}

\begin{theorem}\label{thm:local-stability-connectivity}
    Let $\alpha, \beta \ge 1$, $W_1$ be a $\alpha$-locally stable committee and $W_2$ be a $\beta$-locally stable committee. Then $W_1$ and $W_2$ are connected in the set of $\max(\alpha, \beta) + 2\gamma$-locally stable committees.
\end{theorem}
\begin{proof}
    By \Cref{lem:half_local} we can both connect $W_1$ and $W_2$ to a $(\gamma, \lceil \frac{k}{2}\rceil)$-locally stable committee (and thus $2\gamma$-locally stable committee) of size $\lceil \frac{k}{2}\rceil$ both via $\max(\alpha, \beta) + 2\gamma$-locally stable committees. Thus, these two committees are also connected via $2\gamma$-locally stable committees and the theorem follows.
\end{proof}

\tldrbox{%
    \begin{itemize}[leftmargin=*,topsep=0.25em,itemsep=0.18em,parsep=0pt,partopsep=0pt]
        \item If some $\gamma$-locally stable committee exists for all committee sizes on all subelectorates, any $\alpha$-locally stable committee and any $\beta$-locally stable commmittee can be connected through $(\max\{\alpha,\beta\}+2\gamma)$-locally stable committees (\Cref{thm:local-stability-connectivity}). Especially, if locally stable committee exists on all subprofiles and for all committee sizes, any two locally stable committees can be connected using $3$-locally stable committees. 
    \end{itemize}%
}

\section{Conclusion}

In this paper, we initiated the study of reconfiguring proportional committees in the setting of ordinal multiwinner voting. In particular, we showed that (different from most other proportionality axioms in multiwinner voting), the set of committees satisfying PSC is always connected. This positive result, however, does not extend to the rank-based axioms of \citet{BrPe23a} who can (just like their approval-based multiwinner voting analogs) be highly disconnected. Further, checking whether two committee satisfying such proportionality notions are connected is PSPACE-complete. Our work leaves several possibilitities for future work. For instance, we exclusively studied the sets of committees satisfying a certain axiom and not for instance the set of committees returned by a voting rule. An interesting question arising from our work would be, if for instance the set of committees returned by the expanding approvals rule \citep{AzLe20a} are always connected in rank-JR (analogously to \citet[Theorem~4.5]{DFPS25a}). Further, the exact rank-JR (rank-PJR+) approximation factor which guarantees connectedness of the set of rank-PJR (rank-PJR+) committees remains open. Finally, it might be interesting to study restricted domains such as single-peaked or single-crossing preferences. In such domains, for instance, locally-stable committees are guaranteed to exist \citep{PiSk21a} and it might be interesting it find out if the set of locally stable (or of course PSC/rank-PJR+) committees might also be connected in these domains.

\section{AI Usage}
We used GPT 6-Astra in the development of the proofs. The entire paper is written by ourselves, so the writing is old-fashioned handmade slop.
\bibliographystyle{plainnat}

\bibliography{abb, algo_fork,additions}

\end{document}